\documentclass[letterpaper,11pt]{article}
\usepackage{amsmath, amsthm, amssymb}
\usepackage[usenames, dvipsnames]{color}
\usepackage[normalem]{ulem} %for strikethrough
\usepackage{fullpage}
\usepackage{cite}
\usepackage[numbers, sort&compress]{natbib}
\usepackage[noend]{algorithmic}
\usepackage{tikz, pgfplots}
\usepackage{enumerate}
\usepackage{hyperref}
\usepackage{xspace,color}
\usepackage{graphicx}
\usepackage{caption}
\usepackage{subcaption}
\usepackage{enumitem,linegoal}
\usepackage[linesnumbered,ruled,vlined]{algorithm2e}
\usepackage{comment}	
\usepackage{ctable}					

\newtheorem{fact}{Fact}[section]

\usepackage{mathtools}
\usepackage[flushleft]{threeparttable}
\usepackage{verbatim}
\usepackage{setspace}
\usepackage{bbm}
\usepackage{thm-restate}
\usepackage{footnote}
\usepackage{cleveref}
\crefname{LP}{LP}{LPs}
\crefname{theorem}{Theorem}{Theorems}
\crefname{lemma}{Lemma}{Lemmas}
\crefname{section}{Section}{Sections}
\crefname{subsection}{Section}{Sections}
\crefname{definition}{Definition}{Definitions}
\crefname{figure}{Figure}{Figures}
\crefname{table}{Table}{Tables}
\crefformat{equation}{(#2#1#3)}
\crefname{claim}{Claim}{Claims}
\crefname{observation}{Observation}{Observations}
\crefname{fact}{Fact}{Facts}
\crefname{remark}{Remark}{Remarks}
\crefname{example}{Example}{Examples}
\usepackage{tikz}
\usetikzlibrary{positioning, decorations.pathmorphing}
\usepackage{pgfplots}
\pgfplotsset{compat=1.18}
\usepackage{hyperref}
\usepackage{tikz}
\usetikzlibrary{decorations.pathreplacing}

\makesavenoteenv{tabular}
\makesavenoteenv{table}

\usepackage[margin=1in]{geometry}

\definecolor{darkbrown}{rgb}{0.55,0.27,0.07}
\definecolor{crimsonglory}{rgb}{0,0,0}%{0.75, 0.0, 0.2}

\newcommand\Tstrut{\rule{0pt}{2.6ex}} % "top" strut
\newcommand\Bstrut{\rule[-1.1ex]{0pt}{0pt}} % "bottom" strut
\newcommand{\TBstrut}{\Tstrut\Bstrut} % top&bottom struts

 \newtheorem{theorem}{Theorem}[section]
 
 \newtheorem{lemma}[theorem]{Lemma}

 \newtheorem{definition}[theorem]{Definition}

 \newtheorem{remark}[theorem]{Remark}
\makeatletter
\def\GrabProofArgument[#1]{ #1: \egroup\ignorespaces}
\def\proof{\noindent\textbf\bgroup Proof%
	\@ifnextchar[{\GrabProofArgument}{. \egroup\ignorespaces}}

\makeatother

\usetikzlibrary{arrows,shapes,snakes,automata,backgrounds,petri,calc}
\usepackage[utf8]{inputenc}
\usepackage[T1]{fontenc}

\newcounter{claudecnt}

\newif\ifshowclaudeedits
\showclaudeeditstrue % change to \showclaudeeditsfalse to hide the red (e.g., for submission)

\newcommand{\OPT}{\mathsf{OPT}}
\newcommand{\R}{\mathbb{R}}
\newcommand{\Z}{\mathbb{Z}}
\newcommand{\eps}{\varepsilon}
\newcommand{\tO}{\widetilde{O}}
\newcommand{\inner}[2]{\langle #1,#2\rangle}
\newcommand{\one}{\mathbf{1}}

\newcounter{proccnt}

\newcommand{\QEDA}{\hfill\ensuremath{\blacksquare}}

\newcommand{\konote}[1]{}

\usepackage[normalem]{ulem} %for strikethrough

\title{Faster Pseudopolynomial Time Algorithm for Knapsack}

\author{
 Masoud Seddighin\thanks{Tehran Institute for Advanced Studies.}
 \and
 Saeed Seddighin\thanks{Independent Researcher.}
}

\SetCommentSty{mycommfont}

\SetKwInput{KwInput}{Input}                % Set the Input
\SetKwInput{KwOutput}{Output}  
\begin{document}
	\newcommand{\ignore}[1]{}
\renewcommand{\theenumi}{(\roman{enumi}).}
\renewcommand{\labelenumi}{\theenumi}
\sloppy
\date{}

\maketitle

\thispagestyle{empty}

\begin{abstract}
Given a knapsack instance with $n$ items and capacity $t$, the classic dynamic programming algorithm of Bellman solves the problem in time $O(nt)$. In this work, we improve this runtime to
\[
O\Big(n+\frac{nt\,\log\log\log n}{\log\log n}\Big).
\]
This is the first algorithm that improves upon Bellman's algorithm in general, that is, on every instance and for every relation between $n$ and $t$. All previous improvements are faster only on restricted classes of instances.

\end{abstract}
\section{Introduction}

The 0-1 knapsack problem is one of the most basic problems in combinatorial optimization. We are given $n$ items, where item $i$ has a positive integer weight $w_i$ and a nonnegative integer profit $p_i$, and a knapsack of integer capacity $t$. The goal is to select a subset of the items whose total weight is at most $t$ and whose total profit is as large as possible. Knapsack is among Karp's 21 NP-complete problems, and it has been studied for more than seven decades in computer science and operations research; see the book of Kellerer, Pferschy, and Pisinger~\cite{kellerer2004knapsack} for a broad overview.

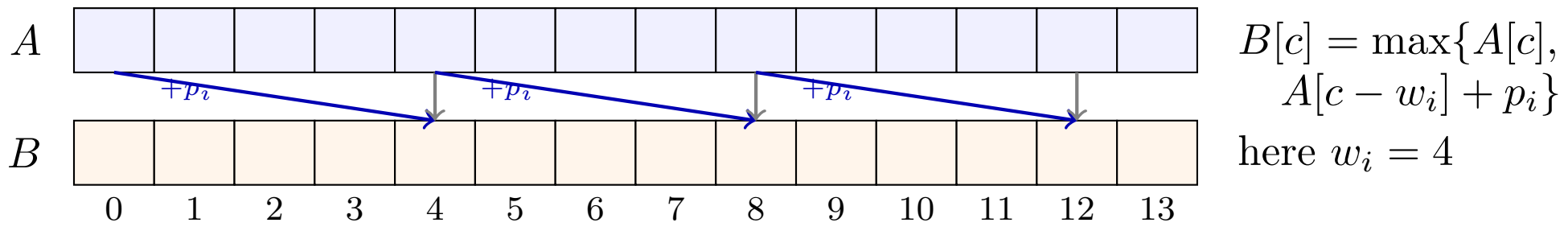
\begin{figure}[h]
\centering
\begin{tikzpicture}[font=\small,x=.66cm,y=.66cm]
\foreach \i in {0,...,13}{
  \draw[fill=blue!6] (\i,1.4) rectangle (\i+1,2.2);
  \draw[fill=orange!8] (\i,0) rectangle (\i+1,.8);
  \node at (\i+.5,-.3) {\scriptsize $\i$};
}
\node[anchor=east] at (-.2,1.8) {$A$};
\node[anchor=east] at (-.2,.4) {$B$};
\foreach \c in {4,8,12}{
  \draw[->,thick,blue!70!black] (\c-4+.5,1.4) -- node[pos=.35,left=-1pt]{\tiny $+p_i$} (\c+.5,.8);
  \draw[->,thick,gray] (\c+.5,1.4) -- (\c+.5,.8);
}
\node[anchor=west,align=left] at (14.3,1.1) {$B[c]=\max\{A[c],$\\ \quad$A[c-w_i]+p_i\}$\\[2pt] here $w_i=4$};
\end{tikzpicture}
\caption{One step of Bellman's dynamic program. The list $A$ stores the best profit for every capacity before item $i$ is added, and $B$ stores it afterwards. Every entry of $B$ is the maximum of two entries of $A$, so one item costs $O(t)$ time.}\label{fig:bellman}
\end{figure}

Since knapsack is NP-hard, the most natural exact algorithms are \emph{pseudopolynomial}: their running time is polynomial in $n$ and in the numerical value of $t$. The textbook algorithm of this type is the dynamic program of Bellman~\cite{bellman1957}. It processes the items one by one and maintains, for every capacity $c\in\{0,1,\ldots,t\}$, the largest profit of a subset of the processed items whose total weight is at most $c$. Adding item $i$ to the processed set changes the value of capacity $c$ to the larger of its old value and the old value of capacity $c-w_i$ plus $p_i$ (see \cref{fig:bellman}). Each item thus costs $O(t)$ time, and the total running time is $O(nt)$.

Despite the simplicity of Bellman's algorithm, no algorithm is known that beats it by any unbounded factor for all $n$ and $t$. A rich line of work obtained faster algorithms in terms of additional parameters, such as the largest weight $w_{\max}$, the largest profit $p_{\max}$, the number $d$ of distinct weights, or the optimal value $\OPT$~\cite{pisinger2003,axiotis2019capacitated,bateni2018fast,polak2021knapsack,bringmann2022faster,bringmann2023near,jin2024knapsack,bringmann2024knapsack,he2024simple,bringmann2024even}; we discuss these results in \cref{sec:related}. These algorithms are much faster than Bellman's algorithm when the corresponding parameter is small. However, all of them depend polynomially on $w_{\max}$, $p_{\max}$, $d$, or $\OPT$, and none of them improves upon $O(nt)$ in general. For example, when $t=n^2$, the weights are of order $t$, and the profits are of order $t^2$, none of these bounds is smaller than $nt$. In other words, before this work, Bellman's algorithm remained the fastest known algorithm for knapsack in general.

On the hardness side, Cygan, Mucha, W{\k{e}}grzycki, and W{\l}odarczyk~\cite{cygan2019problems} and K{\"u}nnemann, Paturi, and Schneider~\cite{kunnemann2017fine} showed that an algorithm for knapsack with running time $O((n+t)^{2-\theta})$, for a constant $\theta>0$, would give a truly subquadratic algorithm for $(\min,+)$-convolution. For many years, this was taken as evidence that Bellman's algorithm is essentially optimal when $n=\Theta(t)$. Conversely, Cygan et al.~\cite{cygan2019problems} reduced knapsack to $(\max,+)$-convolution: if $(\max,+)$-convolution of two sequences of length $\ell$ takes time $\chi(\ell)$, then knapsack can be solved in time $\tO(n+\chi(t))$. For a long time, the best known bound was $\chi(\ell)=\ell^2/2^{\Omega(\sqrt{\log\ell})}$, which follows from the all-pairs shortest paths algorithm of Williams~\cite{williams2018faster}. Very recently, Alman and Vassilevska Williams~\cite{alman2026truly} gave the first truly subcubic algorithm for all-pairs shortest paths with polynomially bounded integer weights, and the exponent was further improved by Saha and Ye~\cite{saha2026simple}. Combined with the reduction of Bremner et al.~\cite{bremner2014necklaces} from $(\min,+)$-convolution to $(\min,+)$-matrix product, these algorithms give a truly subquadratic algorithm for $(\min,+)$-convolution of polynomially bounded integers, and hence the conditional lower bound above no longer applies to such inputs. Plugging this bound into the reduction of Cygan et al., we observe that knapsack with polynomially bounded profits can be solved in time $\tO(n+t^{2-\mu})$ for an absolute constant $\mu>0$. This is a polynomial improvement over Bellman's algorithm when $n$ is close to $t$. However, it is worse than $O(nt)$ whenever $n\le t^{1-\mu}$, and in this regime nothing better than $O(nt)$ was known. No conditional lower bound applies when $n$ is much smaller than $t$; Cygan et al.~\cite{cygan2019problems} even list an $O(t+n^{O(1)})$ algorithm as an open problem.

\subsection{Our Contribution}
In this work, we give the first algorithm that improves upon Bellman's algorithm in general: its running time is $o(nt)$ for every $n$ and $t$, on every instance, without any assumption on the weights, the profits, or the relation between $n$ and $t$.

\begin{theorem}[Main result, informal; see \cref{thm:main}]\label{thm:informal}
There is a deterministic algorithm that solves 0-1 knapsack with $n$ items and capacity $t$ in time
\[
O\Big(n+\frac{nt\,\log\log\log n}{\log\log n}\Big)
\]
on the word RAM, whenever the total profit fits in half of a machine word.
\end{theorem}

The saving over Bellman's algorithm is a factor of $\Theta(\log\log n/\log\log\log n)$. What matters is not the size of the saving but its generality. Every previous improvement over $O(nt)$ is a bound in terms of additional parameters ($w_{\max}$, $p_{\max}$, $d$, or $\OPT$), and on worst-case instances for these parameters it is no better than $O(nt)$; the only bounds in terms of $n$ and $t$ alone, obtained from the reduction to $(\max,+)$-convolution, are worse than $O(nt)$ unless $n\ge t^{1-\mu}$ for a small constant $\mu>0$, even with the recent truly subcubic algorithms for all-pairs shortest paths~\cite{alman2026truly,saha2026simple}. Hence, before this work, no algorithm was known that is faster than Bellman's algorithm on all instances. In this sense, our result is of a different nature from the previous improvements, which are incomparable to it rather than competing with it: each of them is much faster than ours on its own class of instances, while ours applies to all instances.

Bellman's algorithm adds one item at a time. We add $k$ items at a time, for $k=\Theta(\log\log n/\log\log\log n)$, and we show that a whole batch of $k$ items can be added in $O(t)$ time instead of $O(kt)$. The key observation is that if the weights of the $k$ items have no short linear relation modulo a power of two, then the capacities $\{0,\ldots,t\}$ can be covered by small $k$-dimensional cubes, in which adding the $k$ items corresponds to moving along the $k$ coordinate directions. Inside every cube, a simple change of variables makes the order in which the candidate solutions should be considered the same for all capacities, and bit-level parallelism then processes the entire cube in time linear in its size. Items whose weights cannot be grouped into such batches have few distinct weights, and we handle them with the algorithm of Axiotis and Tzamos~\cite{axiotis2019capacitated}. We explain these ideas in detail in \cref{sec:results}.

\subsection{Related Work}\label{sec:related}
Pseudopolynomial algorithms for knapsack have received a lot of attention in recent years, mostly in terms of the parameters $w_{\max}$ and $p_{\max}$. Bateni, Hajiaghayi, Seddighin, and Stein~\cite{bateni2018fast} introduced the convolution and prediction technique and obtained algorithms with running times $\tO((n+t)w_{\max})$ and $\tO(n+t\,p_{\max})$. Axiotis and Tzamos~\cite{axiotis2019capacitated} showed that a set of items of equal weight can be added to a dynamic programming table in linear time, since the best profit of $j$ such items is a concave function of $j$; this gives $O(n+dt)$ for $d$ distinct weights, and we use it as a subroutine. Polak, Rohwedder, and W{\k{e}}grzycki~\cite{polak2021knapsack} obtained $O(n+w_{\max}^3)$ using proximity arguments. Bringmann and Cassis~\cite{bringmann2022faster,bringmann2023near} related knapsack to bounded monotone $(\min,+)$-convolution, and He and Xu~\cite{he2024simple} gave simple algorithms in terms of $n$ and $\min\{w_{\max},p_{\max}\}$. Jin~\cite{jin2024knapsack} and Bringmann~\cite{bringmann2024knapsack} obtained $\tO(n+w_{\max}^2)$, matching the conditional lower bound of~\cite{cygan2019problems,kunnemann2017fine} in terms of $n$ and $w_{\max}$. Bringmann, D{\"u}rr, and Polak~\cite{bringmann2024even} obtained $\tO(n+t\sqrt{p_{\max}})$.

The work closest in spirit to ours is that of Pisinger~\cite{pisinger2003}, who used word-level parallelism to speed up dynamic programs for knapsack-type problems by a logarithmic factor. His running time for 0-1 knapsack is $O(n\bar t/\log\bar t)$ for $\bar t=\max\{t,\OPT\}$, which is better than ours when the optimal value is not much larger than the capacity. In contrast, our bound does not depend on the profits at all. For the special case of subset sum, in which $p_i=w_i$, much faster algorithms are known: Koiliaris and Xu~\cite{koiliaris2019faster} gave a deterministic algorithm with running time $\tO(\sqrt n\,t)$, and Bringmann~\cite{bringmann2017near} gave a randomized algorithm with running time $\tO(n+t)$. Both rely on fast convolution of Boolean vectors, which has no counterpart for arbitrary profits. Most relevant to us, Bringmann, Fischer, and Nakos~\cite{bringmann2025beating} recently showed that Bellman's algorithm for subset sum can be beaten in all regimes, with an output-sensitive running time of $\tO(|S|\sqrt n)$, where $S$ is the set of subset sums up to $t$. Our result can be seen as the analogue of theirs for knapsack with arbitrary profits, where neither bitsets nor fast Boolean convolution are available.

The fine-grained hardness of knapsack was established by Cygan et al.~\cite{cygan2019problems} and K{\"u}nnemann et al.~\cite{kunnemann2017fine}, who related it to $(\min,+)$-convolution. Fast algorithms for $(\min,+)$-convolution, and hence for knapsack when $n$ is close to $t$, follow from the algorithms for all-pairs shortest paths of Chan~\cite{chan2010more} and Williams~\cite{williams2018faster}, and, very recently, from the truly subcubic algorithms of Alman and Vassilevska Williams~\cite{alman2026truly} and Saha and Ye~\cite{saha2026simple}, which refute the $(\min,+)$-convolution hypothesis for polynomially bounded integers. Truly subquadratic $(\min,+)$-convolution has since been used for bounded knapsack parameterized by $w_{\max}$ and $p_{\max}$~\cite{zhou2026bounded}. Our algorithm is complementary to this line of work: it does not use fast convolution, and it is the only known improvement over Bellman's algorithm when $n\le t^{1-\mu}$.

More broadly, our work belongs to a long effort of speeding up classic dynamic programs, either exactly or approximately. Examples include edit distance~\cite{masek1980faster,boroujeni2018approximating,boroujeni2019improved,hajiaghayi2019massively}, longest common subsequence~\cite{hajiaghayi2019approximating,rubinstein2019approximation}, longest increasing subsequence~\cite{mitzenmacher2020dynamic,mitzenmacher2021improved,kociumaka2021improved}, and tree edit distance~\cite{seddighin2022tree}. Like the Four Russians technique of Masek and Paterson~\cite{masek1980faster} for edit distance, our algorithm shaves a slowly growing factor by processing many cells of the dynamic programming table at once. The difference is that the cells of the knapsack table hold arbitrary numbers rather than small values, so they cannot be tabulated; we use the geometry of the weights instead.

Our algorithm uses several classic tools: the LLL lattice basis reduction algorithm~\cite{lenstra1982factoring}, the SMAWK algorithm for totally monotone matrices~\cite{aggarwal1987geometric}, and fusion nodes for sorting a few words in constant time per element~\cite{fredman1993surpassing,patrascu2014dynamic}.

\section{Preliminaries}\label{sec:prelim}

In this section, we define the problem, fix the model of computation, and state the tools that we use. Throughout the paper, lower-case letters denote numbers and upper-case letters denote sets, lists, bit masks, and matrices. We write $[n]=\{1,\ldots,n\}$, and $\log$ denotes the logarithm in base $2$.

\subsection{Knapsack and Bellman's Algorithm}
An instance of 0-1 knapsack consists of $n$ items and a capacity $t\ge1$. Item $i\in[n]$ has a positive integer weight $w_i$ and a nonnegative integer profit $p_i$. The goal is to compute
\[
\OPT=\max\Big\{\sum_{i\in S}p_i\ :\ S\subseteq[n],\ \sum_{i\in S}w_i\le t\Big\}.
\]
Items of weight more than $t$ can never be used, so we discard them and assume $w_i\le t$ for every $i$.

All algorithms in this paper are based on the same kind of table as Bellman's algorithm. A \emph{profile} is a list $A=(A[0],A[1],\ldots,A[t])$ of numbers indexed by the capacities. For a set $S$ of items, the profile of $S$ stores in $A[c]$ the largest total profit of a subset of $S$ whose total weight is at most $c$. The profile of the empty set is identically zero, and $\OPT$ is the last entry of the profile of $[n]$. Adding a single item of weight $w$ and profit $p$ to a profile $A$ gives the profile $B$ with
\[
B[c]=\begin{cases}\max\{A[c],\,A[c-w]+p\}&\text{if }c\ge w,\\ A[c]&\text{otherwise.}\end{cases}
\]
More generally, we add many items at once. A \emph{batch} is a list of $k$ items with weights $w_1,\ldots,w_k$ and profits $p_1,\ldots,p_k$, and we write them as vectors $w=(w_1,\ldots,w_k)$ and $p=(p_1,\ldots,p_k)$. For a vector $\delta\in\{0,1\}^k$, which encodes the subset of the batch that we take, the total weight and profit of the subset are the inner products $\inner w\delta$ and $\inner p\delta$. Adding the batch to a profile $A$ gives the profile
\begin{equation}\label{eq:batch}
B[c]=\max_{\substack{\delta\in\{0,1\}^k\\ \inner w\delta\le c}}\big(A[c-\inner w\delta]+\inner p\delta\big),\qquad 0\le c\le t.
\end{equation}
The choice $\delta=0$ is always feasible, so the maximum is well defined. We refer to the computation of $B$ from $A$ as the \emph{batch update}. By adding the $k$ items one by one, the batch update takes $O(kt)$ time. Our main technical contribution is a batch update in $O(t)$ time for every batch whose weights have no short linear relation modulo a power of two; such batches are called strongly independent and are defined in \cref{def:indep}.

A set of items forms a \emph{weight class} if all of its items have the same weight. For example, the items of weights $3,3,5,3$ form two weight classes: one of three items of weight $3$, and one of a single item of weight $5$. A batch whose items have pairwise distinct weights takes at most one item from every weight class.

\subsection{Model of Computation}
We work on the standard word RAM with words of $\lambda$ bits, where $\lambda\ge\log(n+t+2)$. We assume that the total profit satisfies $\sum_ip_i<2^{\lambda/2}$; for instance, this holds if all profits are bounded by $(n+t)^{C}$ for a constant $C$ and $\lambda\ge(2C+4)\log(n+t+2)$. Then every entry of every profile is a nonnegative integer smaller than $2^{\lambda/2}$. All other numbers in our algorithms that are compared with each other also fit in a single word, except in \cref{sec:classes}, where they fit in a constant number of words. Arithmetic operations, comparisons, bitwise Boolean operations, and shifts on words take constant time. In particular, given a nonzero word, the index of its least significant set bit can be found in constant time~\cite{fredman1993surpassing}, so the set bits of a word $Z$ can be listed in time $O(1+|Z|)$, where $|Z|$ denotes the number of set bits. We identify a subset of a small ordered set $Y$ with its characteristic word, and we call such a word a \emph{mask} over $Y$.

We use the following data structure to sort a few keys in linear time.

\begin{fact}[Dynamic fusion node~\cite{patrascu2014dynamic}]\label{fact:fusion}
There is a data structure that maintains a set of at most $\lambda^{1/4}$ keys, each of which fits in a word, under insertions and rank queries in constant time per operation. In particular, a list of at most $\lambda^{1/4}$ keys can be sorted in time linear in its length.
\end{fact}

\subsection{Concave Updates}
If all items of a batch form a single weight class of weight $w$, then the batch update is simple. Sort their profits so that $p_1\ge p_2\ge\cdots\ge p_b$; then the best profit of $j$ items of this weight is $p_1+\cdots+p_j$, which is a concave function of $j$. Axiotis and Tzamos~\cite{axiotis2019capacitated} showed that the SMAWK algorithm~\cite{aggarwal1987geometric} then performs the update in linear time. We restate this in \cref{sec:classes} for completeness.

\begin{fact}[\cite{axiotis2019capacitated}; see \cref{lem:class}]\label{fact:concave}
Given a profile $A$ and $b$ items of the same weight whose profits are sorted, the profile obtained by adding all $b$ items to $A$ can be computed in $O(t+b)$ time.
\end{fact}

\subsection{Lattices}
A \emph{lattice} $\Lambda\subseteq\Z^k$ of full rank is a subgroup of $\Z^k$ that contains $k$ linearly independent vectors. Every such lattice has a \emph{basis}: a $k\times k$ integer matrix $H$ with $\Lambda=\{Hz:z\in\Z^k\}$. The \emph{determinant} $\det\Lambda=|\det H|$ does not depend on the choice of the basis, and it is equal to the index $|\Z^k/\Lambda|$. The set $H[0,1)^k=\{Hz:z\in[0,1)^k\}$ is called the \emph{fundamental parallelepiped} of $H$; its volume is $\det\Lambda$, and every coset of $\Lambda$ in $\Z^k$ has exactly one point in it. Indeed, for every $z\in\Z^k$, the point $z-H\lfloor H^{-1}z\rfloor$ lies in the coset of $z$ and in $H[0,1)^k$. We denote the columns of a basis $H$ by $h_1,\ldots,h_k$.

For a vector $x$, we write $\|x\|_\infty=\max_i|x_i|$, and for a matrix $M$ we use the induced norm $\|M\|_\infty=\max_i\sum_j|M_{ij}|$, so that $\|Mx\|_\infty\le\|M\|_\infty\|x\|_\infty$.

\section{Our Results and Techniques}\label{sec:results}

In this section, we state our main result formally and explain the main ideas behind its proof.

\begin{theorem}[proven in \cref{sec:main}]\label{thm:main}
There is a deterministic algorithm that, given a knapsack instance with $n$ items and capacity $t$, computes $\OPT$ in time
\[
O\Big(n+\frac{nt\,\log\log\log n}{\log\log n}\Big)
\]
on the word RAM with words of $\lambda\ge\log(n+t+2)$ bits, provided that the total profit is smaller than $2^{\lambda/2}$. The algorithm uses $O(n+t)$ words of memory. Within the same running time, an optimal set of items can also be reported, using $O(n+t+nt\log\log\log n/\log\log n)$ words of memory.
\end{theorem}

Bellman's algorithm processes one item at a time. Our algorithm processes a batch of $k$ items at a time, where
\[
k=\Theta\Big(\frac{\log\log n}{\log\log\log n}\Big),
\]
and performs the batch update~\eqref{eq:batch} in $O(t)$ time instead of $O(kt)$. This saves a factor of $k$, which is exactly the improvement of \cref{thm:main}. Since the saving comes from a batch update that works for an arbitrary profile and for every batch without short relations among its weights, it applies to every instance, which is what makes \cref{thm:main} a general improvement over Bellman's algorithm. We first explain the main idea in an idealized setting, in which the capacities form a $k$-dimensional grid rather than a line. We then explain how we reduce the actual problem to this setting.

\subsection{Warm-up: Bellman's Update on a Grid}\label{sec:warmup}

Before we turn to the actual problem, we solve an idealized version of the batch update~\eqref{eq:batch} that already contains the main idea of our algorithm. The idealized version removes the technical complications of the problem (large weights, the bound $c\le t$, and the fact that different subsets of the batch may have the same total weight) and keeps only the part that we want to speed up: choosing, for every capacity, the best subset of the batch.

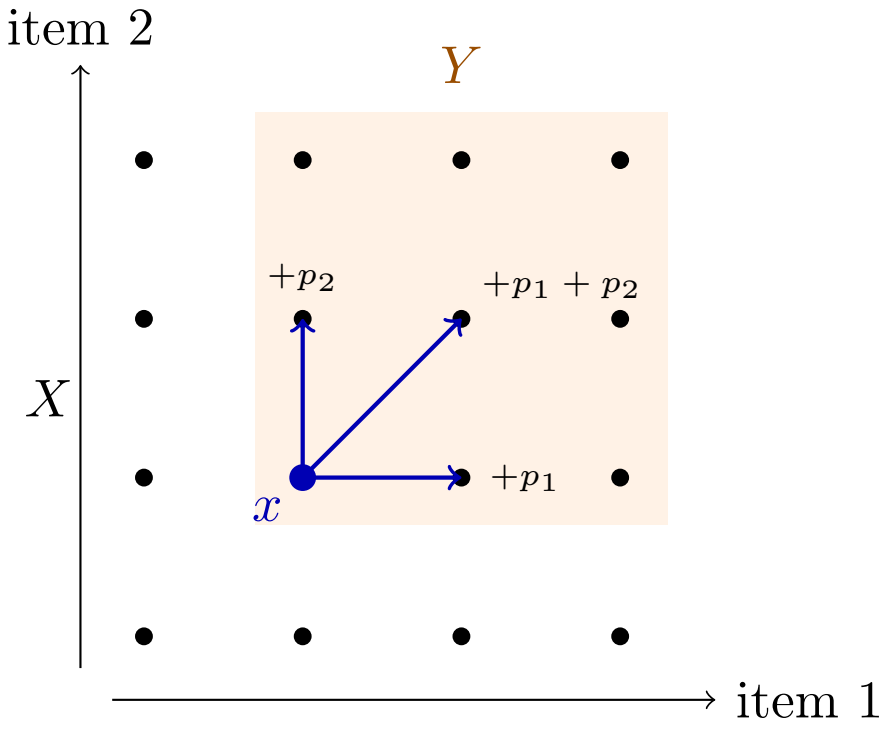
\begin{figure}[h]
\centering
\begin{tikzpicture}[font=\small,scale=1.05]
\fill[orange!10] (.7,.7) rectangle (3.3,3.3);
\foreach \x in {0,...,3}\foreach \y in {0,...,3}{\fill[black] (\x,\y) circle (1.6pt);}
\node[orange!60!black] at (2,3.6) {$Y$};
\node at (-.6,1.5) {$X$};
\draw[->,thick,blue!70!black] (1,1) -- (2,1);
\draw[->,thick,blue!70!black] (1,1) -- (1,2);
\draw[->,thick,blue!70!black] (1,1) -- (2,2);
\fill[blue!70!black] (1,1) circle (2.4pt);
\node[below left,blue!70!black] at (1,1) {$x$};
\node[right] at (2.05,1) {\tiny $+p_1$};
\node[above] at (1,2.05) {\tiny $+p_2$};
\node[above right] at (2,2) {\tiny $+p_1+p_2$};
\draw[->] (-.2,-.4) -- (3.6,-.4) node[right] {item $1$};
\draw[->] (-.4,-.2) -- (-.4,3.6) node[above] {item $2$};
\end{tikzpicture}
\caption{The grid version of the batch update for $k=2$ and $s=3$. Every point $x\in X$ sends its value to the (at most four) points $x+\delta$, $\delta\in\{0,1\}^2$, adding the profit of the items in $\delta$. Every point of $Y$ (shaded) receives a value from all four of its lower neighbors.}\label{fig:grid}
\end{figure}

Formally, fix two integers $k,s\ge1$, and let
\begin{align*}
X&=\{0,1,\ldots,s\}^k &&\text{(the inputs: grid points that hold a value of $A$)}\\
Y&=\{1,2,\ldots,s\}^k &&\text{(the outputs: grid points at which we compute $B$)}\\
v&=|X|=(s+1)^k &&\text{(the number of inputs).}
\end{align*}
For a point $y\in Y$, we call the $2^k$ points $y-\delta$ with $\delta\in\{0,1\}^k$ the \emph{lower neighbors} of $y$; these are the corners of the unit cube that has $y$ as its top corner, and they include $y$ itself (for $\delta=0$). We drop the points with a zero coordinate from $Y$ only to guarantee that all lower neighbors of an output are inputs. We are given a list $A$ of arbitrary nonnegative integers indexed by $X$ and a profit vector $p=(p_1,\ldots,p_k)$; we write $A(x)$ for the entry of $A$ at the point $x$, with parentheses, to distinguish it from the entry $A[c]$ of a profile at the capacity $c$. We want to compute, for every $y\in Y$,
\begin{equation}\label{eq:grid}
B(y)=\max_{\delta\in\{0,1\}^k}\big(A(y-\delta)+\inner p\delta\big).
\end{equation}
Think of the $k$ coordinates as $k$ items, where taking item $i$ moves us one step along the $i$-th coordinate. Then the output $y$ may take any subset $\delta$ of the items, in which case it collects the profit $\inner p\delta$ of these items on top of the value $A(y-\delta)$ at the lower neighbor $y-\delta$ (see \cref{fig:grid}). Adding the $k$ items one by one, that is, applying Bellman's update along one coordinate at a time, computes $B$ in $O(kv)$ time, and evaluating~\eqref{eq:grid} directly takes $O(2^kv)$ time. Our goal is $O(v)$ time, that is, constant time per output, regardless of $k$.

Problem~\eqref{eq:grid} is the batch update~\eqref{eq:batch} in an idealized world. In~\eqref{eq:batch}, an output capacity $c$ considers the $2^k$ subsets $\delta$ of the batch and, for each of them, looks back at the capacity $c-\inner w\delta$, that is, it walks back by $w_i$ for every item $i$ in $\delta$. In~\eqref{eq:grid}, an output $y$ does the same, except that walking back along item $i$ means decreasing the $i$-th coordinate by one. In other words, \eqref{eq:grid} is the batch update in which item $i$ has the ``weight'' $e_i$, the $i$-th unit vector, instead of the number $w_i$, and the capacities are the points of $X$ instead of the numbers $0,\ldots,t$. This world is simpler in two ways: every subset of the batch is feasible at every output, and two different subsets never lead back to the same point. We come back to real weights in \cref{sec:overview}, where we show that the actual batch update can be reduced to many copies of~\eqref{eq:grid}.

If every output ranked its candidates in the same way, we could simply find the best input once and hand its value to many outputs at the same time. This is not the case in~\eqref{eq:grid}: the same input $x$ offers a different amount to different outputs. For $k=2$, it offers $A(x)$ to $y=x$, offers $A(x)+p_1$ to $y=x+e_1$, and offers $A(x)+p_1+p_2$ to $y=x+e_1+e_2$. Hence an input that wins for one output may lose for another, and it seems that every output has to compare its $2^k$ candidates on its own.

The profit collected on the way from $x$ to $y$ is $\inner p{y-x}$, which is the difference of the linear function $\inner p\cdot$ at $y$ and at $x$. The main observation of the warm-up is that, if we measure every value relative to this linear function, the dependence on the output disappears. Formally, define the \emph{potential} $\phi(x)=\inner px$ and the \emph{reduced value} $\eta(x)=A(x)-\phi(x)$ for every $x\in X$. Intuitively, $\phi(x)$ is the profit that is collected by walking from the origin to $x$ along the grid, and $\eta(x)$ measures how much better (or worse) the value $A(x)$ is than this profit. For every $y\in Y$ and every $\delta\in\{0,1\}^k$, the input $x=y-\delta$ satisfies
\begin{align*}
A(y-\delta)+\inner p\delta&=A(x)+\inner p{y-x} &&\text{(since $\delta=y-x$)}\\
&=A(x)-\phi(x)+\phi(y) &&\text{(linearity of the inner product)}\\
&=\eta(x)+\phi(y).
\end{align*}
The term $\phi(y)$ is the same for all candidates of $y$. Therefore
\begin{equation}\label{eq:potential}
B(y)=\phi(y)+\max\big\{\eta(x)\ :\ x\text{ is a lower neighbor of }y\big\}.
\end{equation}
In words, every output $y$ simply wants the lower neighbor of largest reduced value, and the reduced value of an input does not depend on the output. All outputs now agree on a single ranking of the inputs.

This suggests the following procedure. Sort the inputs in decreasing order of reduced value and scan them in this order. When we scan an input $x$, we \emph{settle} every output that has $x$ as a lower neighbor and has not been settled yet, by setting $B(y)=\eta(x)+\phi(y)$. By~\eqref{eq:potential}, this is correct: the first scanned lower neighbor of $y$ has the largest reduced value among all lower neighbors of $y$, so no later input can improve $B(y)$. Every output is settled, since $y$ is a lower neighbor of itself. The scan never compares candidates of an output; the comparisons are all done once, by the sorting.

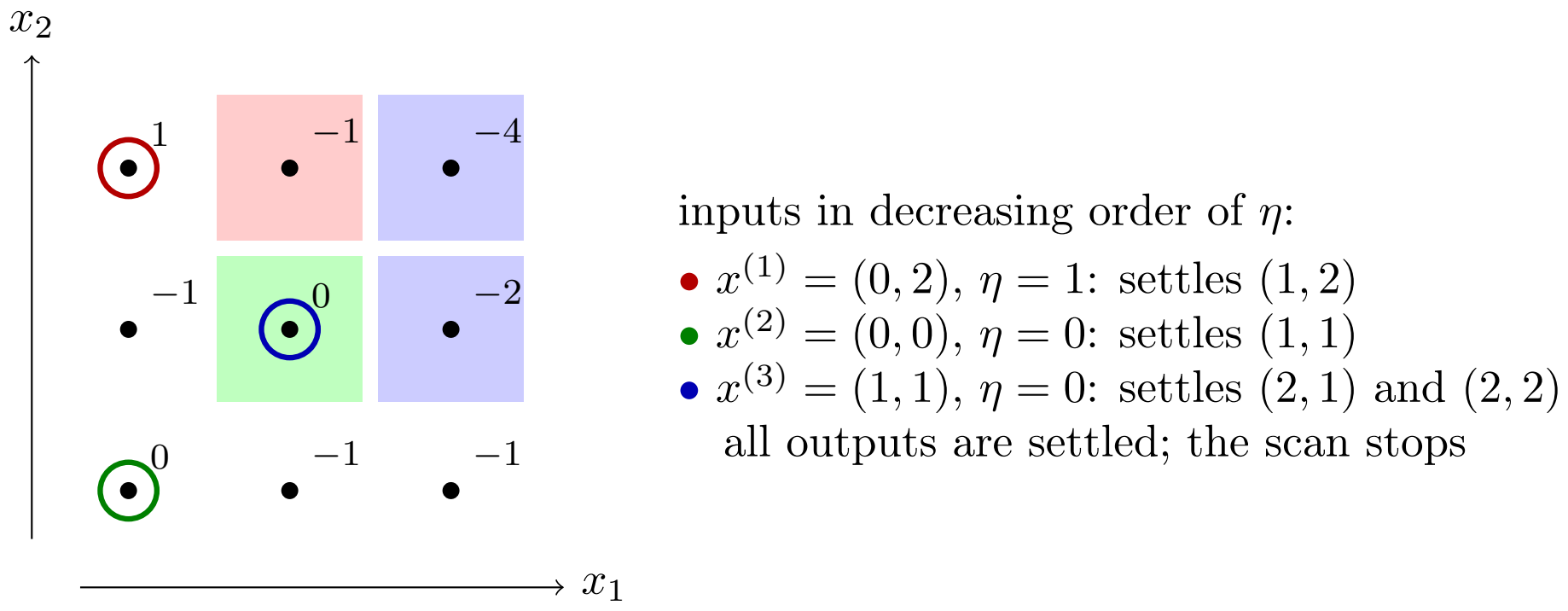
\begin{figure}[h]
\centering
\begin{tikzpicture}[font=\small,scale=1.25]
\def\cell#1#2#3{\fill[#3] (#1-.45,#2-.45) rectangle (#1+.45,#2+.45);}
\cell{1}{2}{red!20}
\cell{1}{1}{green!25}
\cell{2}{1}{blue!20}\cell{2}{2}{blue!20}
\foreach \x/\y/\a/\h in {0/0/0/0,1/0/4/-1,2/0/9/-1,0/1/2/-1,1/1/8/0,2/1/11/-2,0/2/7/1,1/2/10/-1,2/2/12/-4}{
  \fill[black] (\x,\y) circle (1.5pt);
  \node[font=\scriptsize,anchor=south west,inner sep=0pt] at (\x+.13,\y+.13) {$\h$};
}
\draw[very thick,red!70!black] (0,2) circle (5pt);
\draw[very thick,green!50!black] (0,0) circle (5pt);
\draw[very thick,blue!70!black] (1,1) circle (5pt);
\draw[->] (-.3,-.6) -- (2.7,-.6) node[right] {$x_1$};
\draw[->] (-.6,-.3) -- (-.6,2.7) node[above] {$x_2$};
\node[anchor=west,align=left] at (3.3,1) {inputs in decreasing order of $\eta$:\\[3pt]
{\color{red!70!black}$\bullet$} $x^{(1)}=(0,2)$, $\eta=1$: settles $(1,2)$\\
{\color{green!50!black}$\bullet$} $x^{(2)}=(0,0)$, $\eta=0$: settles $(1,1)$\\
{\color{blue!70!black}$\bullet$} $x^{(3)}=(1,1)$, $\eta=0$: settles $(2,1)$ and $(2,2)$\\
\quad all outputs are settled; the scan stops};
\end{tikzpicture}
\caption{The scan of \cref{lem:warmup} on the example of \cref{tab:warmup}. The small number next to every input is its reduced value $\eta$. Each output (a shaded cell of $Y$) is colored by the input that settles it: the first input, in decreasing order of $\eta$, that is one of its lower neighbors. The input $(1,1)$ settles both of its remaining outputs with a single mask operation.}\label{fig:sweep}
\end{figure}

As an example, let $k=2$, $s=2$, and $p=(5,3)$, so that $X=\{0,1,2\}^2$ has nine inputs and $Y=\{1,2\}^2$ has four outputs. \Cref{tab:warmup} lists an arbitrary list $A$ together with $\phi$ and $\eta$, with the inputs sorted by reduced value, and \cref{fig:sweep} shows the scan.
\begin{itemize}
\item The first input is $(0,2)$ with $\eta=1$. Its only output neighbor is $(1,2)$, so $B(1,2)=1+\phi(1,2)=1+11=12$.
\item The second input is $(0,0)$ with $\eta=0$. Its only output neighbor is $(1,1)$, so $B(1,1)=0+\phi(1,1)=0+8=8$.
\item The third input is $(1,1)$ with $\eta=0$. It is a lower neighbor of all four outputs, but only $(2,1)$ and $(2,2)$ are still unsettled, so $B(2,1)=0+13=13$ and $B(2,2)=0+16=16$.
\end{itemize}
All outputs are settled after three inputs, and the remaining six inputs do nothing. One can check that these values agree with~\eqref{eq:grid}; for instance, for $y=(2,2)$ the four candidates are $A(2,2)=12$, $A(1,2)+5=15$, $A(2,1)+3=14$, and $A(1,1)+8=16$, and the largest one is indeed $16$. Notice that the input $(2,2)$ has the largest value $A$ but the smallest reduced value: its value is large only because it has already collected the profits of many items, and once this is accounted for, it is the worst candidate.

\begin{table}[h]
\centering
\begin{tabular}{lccccccccc}
\toprule
$x$ & $(0,2)$ & $(0,0)$ & $(1,1)$ & $(1,0)$ & $(2,0)$ & $(0,1)$ & $(1,2)$ & $(2,1)$ & $(2,2)$\\
\midrule
$A(x)$ & $7$ & $0$ & $8$ & $4$ & $9$ & $2$ & $10$ & $11$ & $12$\\
$\phi(x)=5x_1+3x_2$ & $6$ & $0$ & $8$ & $5$ & $10$ & $3$ & $11$ & $13$ & $16$\\
$\eta(x)=A(x)-\phi(x)$ & $1$ & $0$ & $0$ & $-1$ & $-1$ & $-1$ & $-1$ & $-2$ & $-4$\\
\bottomrule
\end{tabular}
\caption{The example of the warm-up, with $p=(5,3)$. The inputs are sorted in decreasing order of reduced value $\eta$, breaking ties by index.}\label{tab:warmup}
\end{table}

It remains to perform the scan quickly. Which outputs an input $x$ is a lower neighbor of depends only on $x$, $k$, and $s$, and not on $A$ or $p$. When the grid is tiny, namely when $v$ is at most a small power of the word size, this set fits in one machine word as a mask, and we can precompute it once for all batches. Then scanning one input costs a single intersection with the mask of unsettled outputs, plus constant time for every output it settles. Sorting $v$ small keys also takes $O(v)$ time with a fusion node. This gives the following lemma.

\begin{lemma}[Warm-up]\label{lem:warmup}
Suppose that $v=(s+1)^k\le\lambda^{1/4}$, and that every entry of $A$ and the sum $p_1+\cdots+p_k$ are smaller than $2^{\lambda/2}$. After a preprocessing step that depends only on $k$ and $s$ and takes $O(kv^2)$ time, the values $B(y)$ of~\eqref{eq:grid} can be computed for all $y\in Y$ in $O(v)$ time.
\end{lemma}
\begin{proof}
In the preprocessing step, we compute for every $x\in X$ the mask
\[
N_x=\{y\in Y:\ y-x\in\{0,1\}^k\},
\]
that is, the set of outputs that $x$ is a lower neighbor of. Since $|Y|\le v\le\lambda$, every mask fits in a word, and all $v$ masks can be computed in $O(kv^2)$ time by checking all pairs.

Given $A$ and $p$, we compute $\phi(x)$ and $\eta(x)$ for every $x\in X$ by scanning $X$ in lexicographic order, using $\phi(x)=\phi(x-e_i)+p_i$ for any coordinate $i$ with $x_i>0$; this takes $O(v)$ time. Every reduced value satisfies $-s\sum_ip_i\le\eta(x)<2^{\lambda/2}$. We add $s\sum_ip_i$ to every reduced value and append the index of $x$ as $\lceil\log v\rceil$ low-order bits, which makes the keys distinct and breaks ties by index. Every key is then a nonnegative integer smaller than $(s+1)2^{\lambda/2}\cdot2v\le2^{\lambda/2+2\log v+1}\le2^\lambda$, since $s+1\le v\le\lambda^{1/4}$ and $\lambda$ is large; so every key fits in a word. We sort $X$ in decreasing order of the keys in $O(v)$ time using \cref{fact:fusion}. Let $x^{(1)},x^{(2)},\ldots,x^{(v)}$ be the sorted order. We maintain a mask $U$ of the outputs that are not settled yet, initially $U=Y$. For $j=1,2,\ldots,v$ we compute
\[
Z=N_{x^{(j)}}\cap U,
\]
set $B(y)=\eta(x^{(j)})+\phi(y)$ for every $y\in Z$, and remove $Z$ from $U$.

Every output $y$ is settled exactly once, namely by the first input in the sorted order that lies in $\{x:y-x\in\{0,1\}^k\}$. Such an input exists, since $x=y$ is one of them. By the choice of the order, this input has the largest reduced value among the lower neighbors of $y$, so by~\eqref{eq:potential} the value we assign is $B(y)$. Every step of the scan takes $O(1)$ time for the mask operations, plus $O(1)$ time for every settled output. Hence the scan takes $O(v+|Y|)=O(v)$ time.
\end{proof}

Notice that \cref{lem:warmup} works for an arbitrary list $A$: it does not need any structure, such as monotonicity or concavity, of the values. This is crucial, since the profiles of knapsack instances have no useful structure in general. Notice also where the factor $k$ is saved: adding the items one by one touches every output $k$ times, whereas the scan touches every output once, because the comparison among the $2^k$ candidates of all outputs is replaced by a single sort of the inputs.

\subsection{From the Grid to the Capacities}\label{sec:overview}

In the actual problem, item $i$ has weight $w_i$, and the capacities form the line $\{0,\ldots,t\}$, not a grid. The natural way to connect the two is the linear map $x\mapsto c+\inner wx$ for an integer \emph{offset} $c$, which sends a grid point $x\in X$ to a number. We refer to the grid $X$ together with an offset $c$ as a \emph{cube}. Along this map, adding item $i$ increases the number by $w_i$ and moves from $x$ to $x+e_i$, exactly as in the warm-up. For example, for $w=(3,5)$ and $c=10$, the points $(0,0)$, $(1,0)$, $(0,1)$, and $(1,1)$ are sent to $10$, $13$, $15$, and $18$. To use \cref{lem:warmup} for the batch update~\eqref{eq:batch}, we have to overcome three difficulties.

\paragraph{1. Capacities outside the range.} The map $x\mapsto c+\inner wx$ may send points of a cube beyond the capacity $t$. We do not discard such points. Instead, we read the numbers modulo $m$, the smallest power of two larger than $t$. The reason is that the numbers modulo $m$ form a group, so that the capacities obtained from different cubes are governed by a lattice, which is the key to the second difficulty below. Formally, we call $u_x=c+\inner wx$ the \emph{lifted capacity} of $x$ and write it as $u_x=q_xm+r_x$ with $0\le r_x<m$. The point $x$ \emph{represents} the capacity $r_x$, and the \emph{block} $q_x$ counts how many times the cube has wrapped around modulo $m$. A point with $r_x>t$ represents no entry of the profile; we call the other points \emph{valid}, and we use only valid points as outputs.

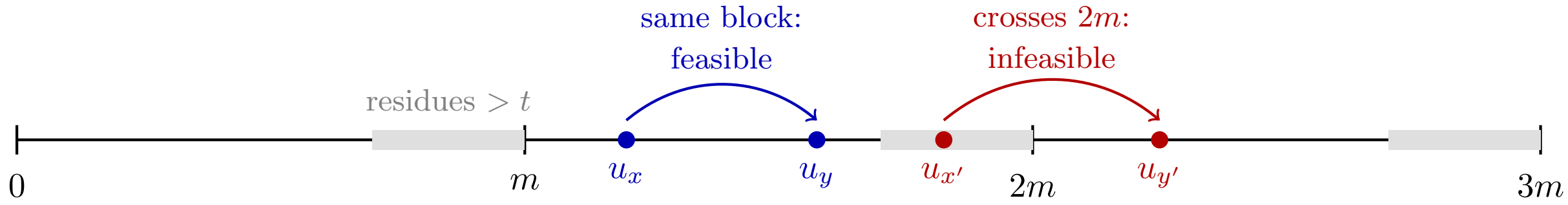
\begin{figure}[h]
\centering
\begin{tikzpicture}[font=\small,x=1.3cm,y=1cm]
\draw[thick] (0,0) -- (12,0);
\foreach \b/\l in {0/{$0$},4/{$m$},8/{$2m$},12/{$3m$}}{\draw[thick] (\b,-.15) -- (\b,.15); \node[below=2pt] at (\b,-.15) {\l};}
\foreach \b in {0,4,8}{\fill[gray!25] (\b+2.8,-.1) rectangle (\b+4,.1);}
\node[gray] at (3.4,.4) {\footnotesize residues $>t$};
\fill[blue!70!black] (4.8,0) circle (2.5pt) node[below=3pt] {$u_x$};
\fill[blue!70!black] (6.3,0) circle (2.5pt) node[below=3pt] {$u_y$};
\draw[->,blue!70!black,thick] (4.8,.2) to[bend left=40] (6.3,.2);
\node[blue!70!black,align=center] at (5.55,1.05) {\footnotesize same block:\\\footnotesize feasible};
\fill[red!70!black] (7.3,0) circle (2.5pt) node[below=3pt] {$u_{x'}$};
\fill[red!70!black] (9.0,0) circle (2.5pt) node[below=3pt] {$u_{y'}$};
\draw[->,red!70!black,thick] (7.3,.2) to[bend left=40] (9.0,.2);
\node[red!70!black,align=center] at (8.15,1.05) {\footnotesize crosses $2m$:\\\footnotesize infeasible};
\end{tikzpicture}
\caption{Lifted capacities. A point $x$ of a cube represents the capacity $r_x=u_x\bmod m$. A transition from $x$ to $y=x+\delta$ is a feasible choice of the subset $\delta$ at capacity $r_y$ exactly when $u_x$ and $u_y$ lie in the same block $[qm,(q+1)m)$. Residues larger than $t$ (shaded) are ignored.}\label{fig:lift}
\end{figure}

Reading the numbers modulo $m$ creates a new problem: if a lower neighbor $x=y-\delta$ of an output $y$ lies in an earlier block than $y$, then $\inner w\delta>r_y$, so the subset $\delta$ does not fit into the capacity $r_y$, although $x$ and $y$ are neighbors in the grid. We show in \cref{sec:cube} that this is the only obstruction: a subset $\delta$ is feasible at the capacity $r_y$ if and only if $x=y-\delta$ satisfies $q_x=q_y$, that is, if and only if the move from $x$ to $y$ does not cross a multiple of $m$ (see \cref{fig:lift}). This condition costs one more mask per block, and it does not affect the running time of the scan. Notice that the blocks are defined separately for every cube, relative to its own offset. The cubes never need to agree on blocks, since every cube reads only the old profile and writes only entries of the new profile.

\paragraph{2. Covering all capacities with few cube points.} A single cube covers at most $v$ capacities, so we need many cubes with different offsets, and we need every capacity $r\in\{0,\ldots,t\}$ to be represented by an output point of some cube. On the other hand, the total number of points of all cubes must be $O(t)$, since otherwise the scan costs more than $O(t)$ in total.

\begin{figure}[h]
\centering
\begin{tikzpicture}[font=\small,scale=.8]
\fill[blue!12] (0,0) -- (2,2) -- (-1,3) -- (-3,1) -- cycle;
\draw[thick,blue!70!black] (0,0) -- (2,2) -- (-1,3) -- (-3,1) -- cycle;
\fill[orange!20] (2.6,0.6) rectangle (4.4,2.4);
\draw[very thick,dashed,orange!70!black] (1.65,-0.35) rectangle (4.4,2.4);
\fill[black] (-4,-1) circle (1.3pt);
\node[font=\footnotesize,anchor=south west,inner sep=1pt] at (-4,-1) {$1$};
\fill[black] (-4,0) circle (1.3pt);
\node[font=\footnotesize,anchor=south west,inner sep=1pt] at (-4,0) {$4$};
\fill[black] (-4,1) circle (1.3pt);
\node[font=\footnotesize,anchor=south west,inner sep=1pt] at (-4,1) {$7$};
\fill[black] (-4,2) circle (1.3pt);
\node[font=\footnotesize,anchor=south west,inner sep=1pt] at (-4,2) {$2$};
\fill[black] (-4,3) circle (1.3pt);
\node[font=\footnotesize,anchor=south west,inner sep=1pt] at (-4,3) {$5$};
\fill[red!75!black] (-4,4) circle (3pt);
\node[font=\footnotesize,anchor=south west,inner sep=1pt] at (-4,4) {$0$};
\fill[black] (-3,-1) circle (1.3pt);
\node[font=\footnotesize,anchor=south west,inner sep=1pt] at (-3,-1) {$2$};
\fill[black] (-3,0) circle (1.3pt);
\node[font=\footnotesize,anchor=south west,inner sep=1pt] at (-3,0) {$5$};
\fill[red!75!black] (-3,1) circle (3pt);
\node[font=\footnotesize,anchor=south west,inner sep=1pt] at (-3,1) {$0$};
\fill[black] (-3,2) circle (1.3pt);
\node[font=\footnotesize,anchor=south west,inner sep=1pt] at (-3,2) {$3$};
\fill[black] (-3,3) circle (1.3pt);
\node[font=\footnotesize,anchor=south west,inner sep=1pt] at (-3,3) {$6$};
\fill[black] (-3,4) circle (1.3pt);
\node[font=\footnotesize,anchor=south west,inner sep=1pt] at (-3,4) {$1$};
\fill[black] (-2,-1) circle (1.3pt);
\node[font=\footnotesize,anchor=south west,inner sep=1pt] at (-2,-1) {$3$};
\fill[black] (-2,0) circle (1.3pt);
\node[font=\footnotesize,anchor=south west,inner sep=1pt] at (-2,0) {$6$};
\fill[black] (-2,1) circle (1.3pt);
\node[font=\footnotesize,anchor=south west,inner sep=1pt] at (-2,1) {\bfseries\color{blue!70!black}$1$};
\fill[black] (-2,2) circle (1.3pt);
\node[font=\footnotesize,anchor=south west,inner sep=1pt] at (-2,2) {$4$};
\fill[black] (-2,3) circle (1.3pt);
\node[font=\footnotesize,anchor=south west,inner sep=1pt] at (-2,3) {$7$};
\fill[black] (-2,4) circle (1.3pt);
\node[font=\footnotesize,anchor=south west,inner sep=1pt] at (-2,4) {$2$};
\fill[black] (-1,-1) circle (1.3pt);
\node[font=\footnotesize,anchor=south west,inner sep=1pt] at (-1,-1) {$4$};
\fill[black] (-1,0) circle (1.3pt);
\node[font=\footnotesize,anchor=south west,inner sep=1pt] at (-1,0) {$7$};
\fill[black] (-1,1) circle (1.3pt);
\node[font=\footnotesize,anchor=south west,inner sep=1pt] at (-1,1) {\bfseries\color{blue!70!black}$2$};
\fill[black] (-1,2) circle (1.3pt);
\node[font=\footnotesize,anchor=south west,inner sep=1pt] at (-1,2) {\bfseries\color{blue!70!black}$5$};
\fill[red!75!black] (-1,3) circle (3pt);
\node[font=\footnotesize,anchor=south west,inner sep=1pt] at (-1,3) {$0$};
\fill[black] (-1,4) circle (1.3pt);
\node[font=\footnotesize,anchor=south west,inner sep=1pt] at (-1,4) {$3$};
\fill[black] (0,-1) circle (1.3pt);
\node[font=\footnotesize,anchor=south west,inner sep=1pt] at (0,-1) {$5$};
\fill[red!75!black] (0,0) circle (3pt);
\node[font=\footnotesize,anchor=south west,inner sep=1pt] at (0,0) {\bfseries\color{blue!70!black}$0$};
\fill[black] (0,1) circle (1.3pt);
\node[font=\footnotesize,anchor=south west,inner sep=1pt] at (0,1) {\bfseries\color{blue!70!black}$3$};
\fill[black] (0,2) circle (1.3pt);
\node[font=\footnotesize,anchor=south west,inner sep=1pt] at (0,2) {\bfseries\color{blue!70!black}$6$};
\fill[black] (0,3) circle (1.3pt);
\node[font=\footnotesize,anchor=south west,inner sep=1pt] at (0,3) {$1$};
\fill[black] (0,4) circle (1.3pt);
\node[font=\footnotesize,anchor=south west,inner sep=1pt] at (0,4) {$4$};
\fill[black] (1,-1) circle (1.3pt);
\node[font=\footnotesize,anchor=south west,inner sep=1pt] at (1,-1) {$6$};
\fill[black] (1,0) circle (1.3pt);
\node[font=\footnotesize,anchor=south west,inner sep=1pt] at (1,0) {$1$};
\fill[black] (1,1) circle (1.3pt);
\node[font=\footnotesize,anchor=south west,inner sep=1pt] at (1,1) {\bfseries\color{blue!70!black}$4$};
\fill[black] (1,2) circle (1.3pt);
\node[font=\footnotesize,anchor=south west,inner sep=1pt] at (1,2) {\bfseries\color{blue!70!black}$7$};
\fill[black] (1,3) circle (1.3pt);
\node[font=\footnotesize,anchor=south west,inner sep=1pt] at (1,3) {$2$};
\fill[black] (1,4) circle (1.3pt);
\node[font=\footnotesize,anchor=south west,inner sep=1pt] at (1,4) {$5$};
\fill[black] (2,-1) circle (1.3pt);
\node[font=\footnotesize,anchor=south west,inner sep=1pt] at (2,-1) {$7$};
\fill[black] (2,0) circle (1.3pt);
\node[font=\footnotesize,anchor=south west,inner sep=1pt] at (2,0) {$2$};
\fill[black] (2,1) circle (1.3pt);
\node[font=\footnotesize,anchor=south west,inner sep=1pt] at (2,1) {$5$};
\fill[red!75!black] (2,2) circle (3pt);
\node[font=\footnotesize,anchor=south west,inner sep=1pt] at (2,2) {$0$};
\fill[black] (2,3) circle (1.3pt);
\node[font=\footnotesize,anchor=south west,inner sep=1pt] at (2,3) {$3$};
\fill[black] (2,4) circle (1.3pt);
\node[font=\footnotesize,anchor=south west,inner sep=1pt] at (2,4) {$6$};
\fill[red!75!black] (3,-1) circle (3pt);
\node[font=\footnotesize,anchor=south west,inner sep=1pt] at (3,-1) {$0$};
\fill[black] (3,0) circle (1.3pt);
\node[font=\footnotesize,anchor=south west,inner sep=1pt] at (3,0) {$3$};
\fill[black] (3,1) circle (1.3pt);
\node[font=\footnotesize,anchor=south west,inner sep=1pt] at (3,1) {$6$};
\fill[black] (3,2) circle (1.3pt);
\node[font=\footnotesize,anchor=south west,inner sep=1pt] at (3,2) {$1$};
\fill[black] (3,3) circle (1.3pt);
\node[font=\footnotesize,anchor=south west,inner sep=1pt] at (3,3) {$4$};
\fill[black] (3,4) circle (1.3pt);
\node[font=\footnotesize,anchor=south west,inner sep=1pt] at (3,4) {$7$};
\fill[black] (4,-1) circle (1.3pt);
\node[font=\footnotesize,anchor=south west,inner sep=1pt] at (4,-1) {$1$};
\fill[black] (4,0) circle (1.3pt);
\node[font=\footnotesize,anchor=south west,inner sep=1pt] at (4,0) {$4$};
\fill[black] (4,1) circle (1.3pt);
\node[font=\footnotesize,anchor=south west,inner sep=1pt] at (4,1) {$7$};
\fill[black] (4,2) circle (1.3pt);
\node[font=\footnotesize,anchor=south west,inner sep=1pt] at (4,2) {$2$};
\fill[black] (4,3) circle (1.3pt);
\node[font=\footnotesize,anchor=south west,inner sep=1pt] at (4,3) {$5$};
\fill[red!75!black] (4,4) circle (3pt);
\node[font=\footnotesize,anchor=south west,inner sep=1pt] at (4,4) {$0$};
\fill[black] (5,-1) circle (1.3pt);
\node[font=\footnotesize,anchor=south west,inner sep=1pt] at (5,-1) {$2$};
\fill[black] (5,0) circle (1.3pt);
\node[font=\footnotesize,anchor=south west,inner sep=1pt] at (5,0) {$5$};
\fill[red!75!black] (5,1) circle (3pt);
\node[font=\footnotesize,anchor=south west,inner sep=1pt] at (5,1) {$0$};
\fill[black] (5,2) circle (1.3pt);
\node[font=\footnotesize,anchor=south west,inner sep=1pt] at (5,2) {$3$};
\fill[black] (5,3) circle (1.3pt);
\node[font=\footnotesize,anchor=south west,inner sep=1pt] at (5,3) {$6$};
\fill[black] (5,4) circle (1.3pt);
\node[font=\footnotesize,anchor=south west,inner sep=1pt] at (5,4) {$1$};
\fill[orange!70!black] (2,0) circle (2.4pt);
\node[orange!70!black,below=2pt] at (2,0) {$o$};
\draw[->] (-4.5,-1.6) -- (5.8,-1.6) node[right] {$z_1$};
\draw[->] (-4.6,-1.5) -- (-4.6,4.8) node[above] {$z_2$};
\end{tikzpicture}
\caption{The labelled grid for $w=(1,3)$ and $m=8$. Every integer point $z$ is labelled with $\psi(z)=(z_1+3z_2)\bmod8$, and the points with label $0$ (large) form the lattice $\Lambda$. The parallelepiped $P$ spanned by $h_1=(2,2)$ and $h_2=(-3,1)$ contains exactly one integer point with every label $0,1,\ldots,7$ (bold). The dashed window is the cube with $s=2$ and offset $c=\psi(o)=2$ for $o=(2,0)$; its point $x=(1,1)$ represents $(2+1+3)\bmod 8=6$, which is the label of $o+x=(3,1)$. Its outputs (shaded) represent the labels $6$, $7$, $1$, and $2$.}\label{fig:labels}
\end{figure}
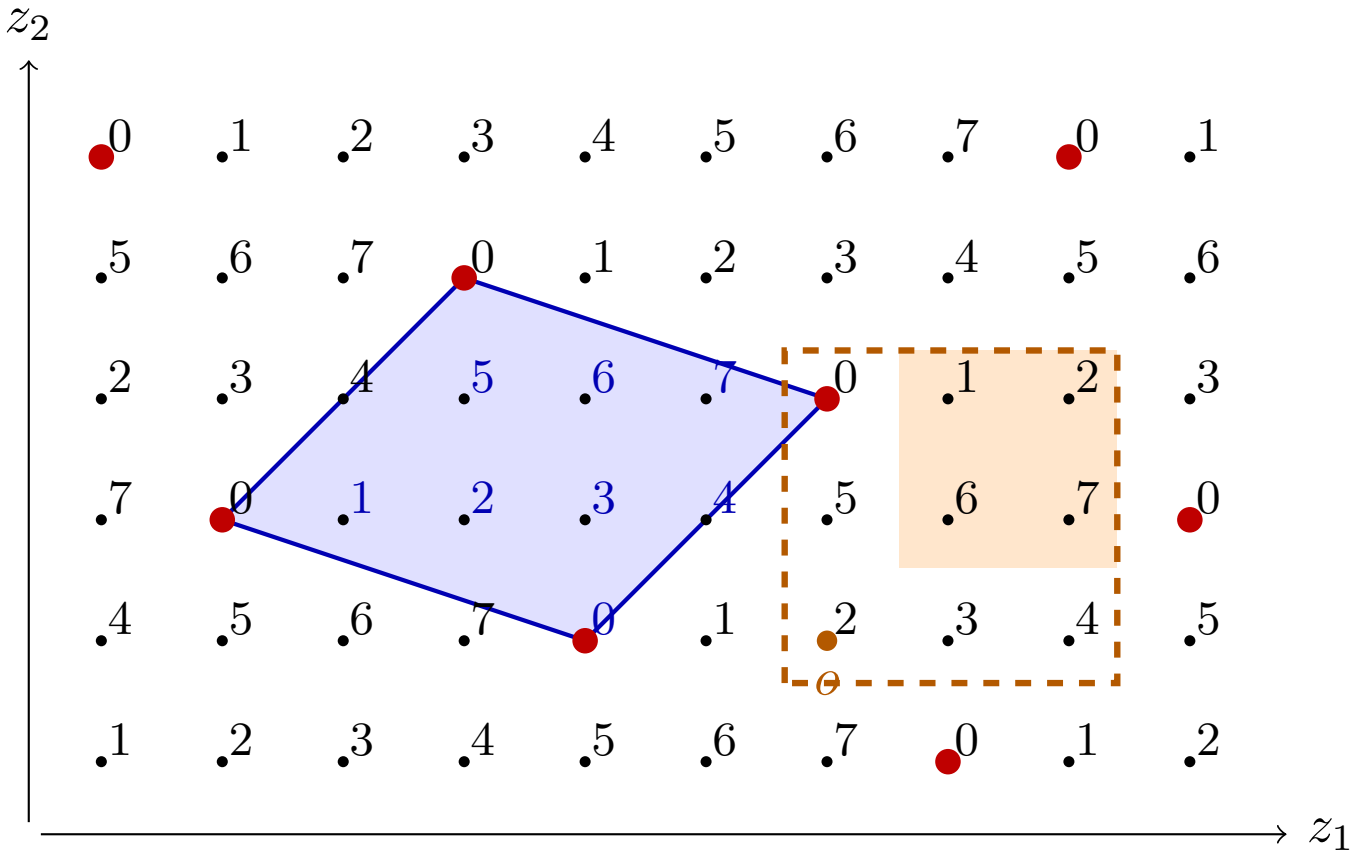

To choose the offsets, it is convenient to view all cubes as windows of a single infinite grid. We label every integer point $z\in\Z^k$ with the residue
\[
\psi(z)=\inner wz\bmod m.
\]
For a point $o\in\Z^k$, consider the cube with offset $c=\psi(o)$. Its point $x\in X$ represents the capacity
\begin{align*}
(c+\inner wx)\bmod m&=(\inner wo+\inner wx)\bmod m &&\text{(since $c\equiv\inner wo\pmod m$)}\\
&=\psi(o+x) &&\text{(linearity of the inner product)},
\end{align*}
which is the label of the point $o+x$. In other words, this cube is the window $o+X$ of the labelled grid, and its outputs are the points of $o+Y$, each representing its own label (see \cref{fig:labels}). Choosing the cubes thus amounts to choosing windows, and a capacity $r$ is covered if some window has an output point with label $r$.

The labels repeat periodically. The points with label $0$ form the lattice
\[
\Lambda=\big\{z\in\Z^k:\ \inner wz\equiv0\pmod m\big\},
\]
and two points have the same label exactly when their difference lies in $\Lambda$. Assume for this overview that some weight $w_i$ is odd; then every residue modulo $m$ is a label, and $\det\Lambda=m$. A fundamental parallelepiped $P$ of $\Lambda$ contains exactly one integer point with every label, so all capacities are covered as soon as every integer point of $P$ is an output of some window. Hence it suffices to cover $P$ by windows.

\begin{figure}[h]
\centering
\begin{tikzpicture}[scale=0.55,font=\small]
\draw[gray!25] (-4,-2) grid (7,9);
\draw[orange!70!black,fill=orange!15] (-3,5) rectangle (-2,6);
\draw[orange!70!black,fill=orange!15] (-3,6) rectangle (-2,7);
\draw[orange!70!black,fill=orange!15] (-2,2) rectangle (-1,3);
\draw[orange!70!black,fill=orange!15] (-2,3) rectangle (-1,4);
\draw[orange!70!black,fill=orange!15] (-2,4) rectangle (-1,5);
\draw[orange!70!black,fill=orange!15] (-2,5) rectangle (-1,6);
\draw[orange!70!black,fill=orange!15] (-2,6) rectangle (-1,7);
\draw[orange!70!black,fill=orange!15] (-1,-1) rectangle (0,0);
\draw[orange!70!black,fill=orange!15] (-1,0) rectangle (0,1);
\draw[orange!70!black,fill=orange!15] (-1,1) rectangle (0,2);
\draw[orange!70!black,fill=orange!15] (-1,2) rectangle (0,3);
\draw[orange!70!black,fill=orange!15] (-1,3) rectangle (0,4);
\draw[orange!70!black,fill=orange!15] (-1,4) rectangle (0,5);
\draw[orange!70!black,fill=orange!15] (-1,5) rectangle (0,6);
\draw[orange!70!black,fill=orange!15] (-1,6) rectangle (0,7);
\draw[orange!70!black,fill=orange!15] (0,-1) rectangle (1,0);
\draw[orange!70!black,fill=orange!15] (0,0) rectangle (1,1);
\draw[orange!70!black,fill=orange!15] (0,1) rectangle (1,2);
\draw[orange!70!black,fill=orange!15] (0,2) rectangle (1,3);
\draw[orange!70!black,fill=orange!15] (0,3) rectangle (1,4);
\draw[orange!70!black,fill=orange!15] (0,4) rectangle (1,5);
\draw[orange!70!black,fill=orange!15] (0,5) rectangle (1,6);
\draw[orange!70!black,fill=orange!15] (0,6) rectangle (1,7);
\draw[orange!70!black,fill=orange!15] (1,0) rectangle (2,1);
\draw[orange!70!black,fill=orange!15] (1,1) rectangle (2,2);
\draw[orange!70!black,fill=orange!15] (1,2) rectangle (2,3);
\draw[orange!70!black,fill=orange!15] (1,3) rectangle (2,4);
\draw[orange!70!black,fill=orange!15] (1,4) rectangle (2,5);
\draw[orange!70!black,fill=orange!15] (1,5) rectangle (2,6);
\draw[orange!70!black,fill=orange!15] (1,6) rectangle (2,7);
\draw[orange!70!black,fill=orange!15] (2,0) rectangle (3,1);
\draw[orange!70!black,fill=orange!15] (2,1) rectangle (3,2);
\draw[orange!70!black,fill=orange!15] (2,2) rectangle (3,3);
\draw[orange!70!black,fill=orange!15] (2,3) rectangle (3,4);
\draw[orange!70!black,fill=orange!15] (2,4) rectangle (3,5);
\draw[orange!70!black,fill=orange!15] (2,5) rectangle (3,6);
\draw[orange!70!black,fill=orange!15] (2,6) rectangle (3,7);
\draw[orange!70!black,fill=orange!15] (2,7) rectangle (3,8);
\draw[orange!70!black,fill=orange!15] (3,0) rectangle (4,1);
\draw[orange!70!black,fill=orange!15] (3,1) rectangle (4,2);
\draw[orange!70!black,fill=orange!15] (3,2) rectangle (4,3);
\draw[orange!70!black,fill=orange!15] (3,3) rectangle (4,4);
\draw[orange!70!black,fill=orange!15] (3,4) rectangle (4,5);
\draw[orange!70!black,fill=orange!15] (3,5) rectangle (4,6);
\draw[orange!70!black,fill=orange!15] (3,6) rectangle (4,7);
\draw[orange!70!black,fill=orange!15] (3,7) rectangle (4,8);
\draw[orange!70!black,fill=orange!15] (4,0) rectangle (5,1);
\draw[orange!70!black,fill=orange!15] (4,1) rectangle (5,2);
\draw[orange!70!black,fill=orange!15] (4,2) rectangle (5,3);
\draw[orange!70!black,fill=orange!15] (4,3) rectangle (5,4);
\draw[orange!70!black,fill=orange!15] (4,4) rectangle (5,5);
\draw[orange!70!black,fill=orange!15] (5,0) rectangle (6,1);
\draw[orange!70!black,fill=orange!15] (5,1) rectangle (6,2);
\fill[blue!20,opacity=.7] (0,0) -- (5,1) -- (3,7) -- (-2,6) -- cycle;
\draw[thick,blue!70!black] (0,0) -- (5,1) -- (3,7) -- (-2,6) -- cycle;
\fill[black] (-1,3) circle (2pt);
\fill[black] (-1,4) circle (2pt);
\fill[black] (-1,5) circle (2pt);
\fill[black] (-1,6) circle (2pt);
\fill[black] (0,0) circle (2pt);
\fill[black] (0,1) circle (2pt);
\fill[black] (0,2) circle (2pt);
\fill[black] (0,3) circle (2pt);
\fill[black] (0,4) circle (2pt);
\fill[black] (0,5) circle (2pt);
\fill[black] (0,6) circle (2pt);
\fill[black] (1,1) circle (2pt);
\fill[black] (1,2) circle (2pt);
\fill[black] (1,3) circle (2pt);
\fill[black] (1,4) circle (2pt);
\fill[black] (1,5) circle (2pt);
\fill[black] (1,6) circle (2pt);
\fill[black] (2,1) circle (2pt);
\fill[black] (2,2) circle (2pt);
\fill[black] (2,3) circle (2pt);
\fill[black] (2,4) circle (2pt);
\fill[black] (2,5) circle (2pt);
\fill[black] (2,6) circle (2pt);
\fill[black] (3,1) circle (2pt);
\fill[black] (3,2) circle (2pt);
\fill[black] (3,3) circle (2pt);
\fill[black] (3,4) circle (2pt);
\fill[black] (3,5) circle (2pt);
\fill[black] (3,6) circle (2pt);
\fill[black] (4,1) circle (2pt);
\fill[black] (4,2) circle (2pt);
\fill[black] (4,3) circle (2pt);
\fill[red!75!black] (0,0) circle (4pt);
\fill[red!75!black] (5,1) circle (4pt);
\fill[red!75!black] (3,7) circle (4pt);
\fill[red!75!black] (-2,6) circle (4pt);
\draw[->,very thick,red!75!black] (0,0) -- (5,1) node[below right] {$h_1$};
\draw[->,very thick,red!75!black] (0,0) -- (-2,6) node[above left] {$h_2$};

\node[blue!60!black] at (1.6,3.6) {$P$};
\node[anchor=west,align=left] at (8,3) {{\color{red!75!black}$\bullet$} points of $\Lambda$ at the corners of $P$\\{\color{black}$\bullet$} integer points of $P$: one per capacity\\{\color{blue!70!black}$\blacksquare$} fundamental parallelepiped $P$\\{\color{orange!80!black}$\blacksquare$} boxes of side $s=1$ that meet $P$};
\end{tikzpicture}
\caption{The tiling for $w=(1,27)$, $m=32$, and $s=1$. The lattice $\Lambda$ consists of the integer points $x$ with $x_1+27x_2\equiv0\pmod{32}$; for instance, $h_1=(5,1)$ and $h_2=(-2,6)$ lie in $\Lambda$, since $5+27=32$ and $-2+162=5\cdot32$, and they form an LLL-reduced basis. The fundamental parallelepiped $P$ has area $\det\Lambda=32$ and exactly $32$ integer points, one for every residue modulo $32$. The $53$ boxes that meet $P$ have total area $53$, which is within a constant factor of the area of $P$.}\label{fig:lattice}
\end{figure}
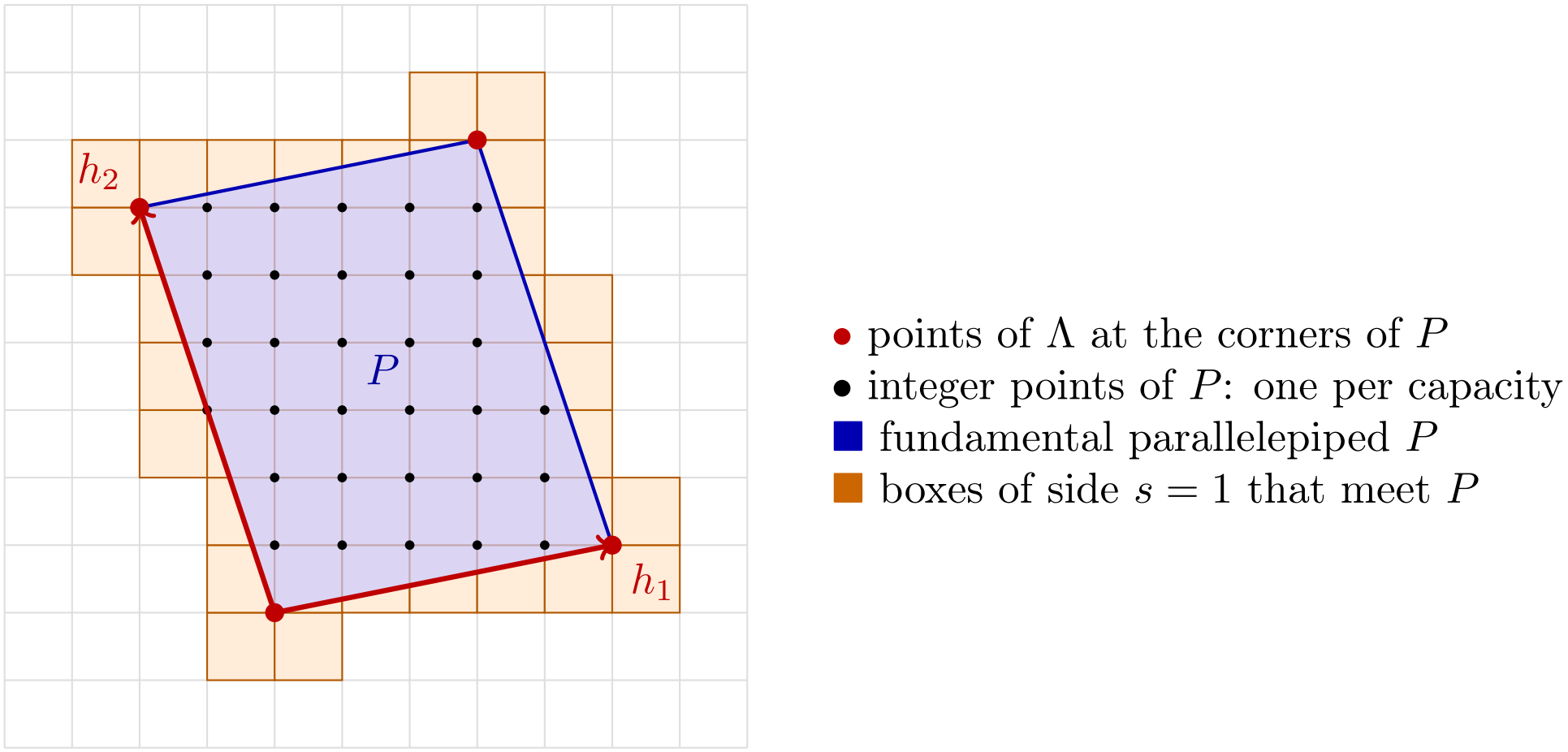

To cover $P$, we partition $\R^k$ into the \emph{boxes} $o+[0,s]^k$ with $o\in s\Z^k$, and we use the window $o+X$ for every box that meets $P$. Since $P$ has $\det\Lambda=m$ integer points and we can afford $O(m)$ cube points, the boxes that meet $P$ must have total volume $O(m)$, that is, they must cover $P$ without much waste. This is the case if $P$ is \emph{fat}, that is, if $P$ is long compared with $s$ in every direction (see \cref{fig:lattice,fig:thin}). Formally, the coordinates of a point $x$ in the basis $H$ of $P$ are the entries of $H^{-1}x$, and $P$ consists of the points whose coordinates lie in $[0,1]$. A step of length $s$ in the $\infty$-norm changes the coordinates by at most $s\|H^{-1}\|_\infty$. Hence, if $s\|H^{-1}\|_\infty$ is small, then every box that meets $P$ lies in a slightly enlarged copy of $P$, and the total volume of these boxes is only a constant factor larger than $\det\Lambda$. We show in \cref{sec:tiling} that an LLL-reduced basis (defined in \cref{sec:fat}) gives a fat parallelepiped whenever $\Lambda$ has no short nonzero vector, and that the boxes that meet $P$ can be listed in $O(t)$ time. If all weights are even, then $\inner wx\bmod m$ takes only the multiples of $g=\gcd(m,w_1,\ldots,w_k)$, and we use $g$ copies of every cube, shifted by $0,1,\ldots,g-1$ (see \cref{sec:tiling}).

\paragraph{3. Batches without short relations.} The lattice $\Lambda$ has a short nonzero vector exactly when the weights of the batch satisfy a short linear relation modulo $m$; for example, two equal weights give the vector $e_1-e_2$. In this case the parallelepiped is thin in the direction of the short vector, and it cannot be covered efficiently (see \cref{fig:thin}). We call a batch \emph{strongly independent} (see \cref{def:indep} for the formal definition) if there is no relation with coefficients of absolute value at most a threshold $\rho=2^{2k+3}k^2s$; this threshold is exactly what the analysis of the fat parallelepiped requires. Not every set of items can be split into strongly independent batches, but we show in \cref{sec:grouping} that a short relation involving a new weight forbids only few residues for it. Hence, as long as the remaining items have many distinct weights, we can greedily select a strongly independent batch of $k$ items with distinct weights. When this is no longer possible, few distinct weights remain, and we add these items with the concave updates of \cref{fact:concave}.

\begin{figure}[h]
\centering
\begin{subfigure}[b]{.42\textwidth}
\centering
\begin{tikzpicture}[scale=0.27,font=\small]
\draw[gray!25] (-5,-3) grid (7,9);
\draw[orange!70!black,fill=orange!15] (-4,4) rectangle (-2,6);
\draw[orange!70!black,fill=orange!15] (-4,6) rectangle (-2,8);
\draw[orange!70!black,fill=orange!15] (-2,-2) rectangle (0,0);
\draw[orange!70!black,fill=orange!15] (-2,0) rectangle (0,2);
\draw[orange!70!black,fill=orange!15] (-2,2) rectangle (0,4);
\draw[orange!70!black,fill=orange!15] (-2,4) rectangle (0,6);
\draw[orange!70!black,fill=orange!15] (-2,6) rectangle (0,8);
\draw[orange!70!black,fill=orange!15] (0,-2) rectangle (2,0);
\draw[orange!70!black,fill=orange!15] (0,0) rectangle (2,2);
\draw[orange!70!black,fill=orange!15] (0,2) rectangle (2,4);
\draw[orange!70!black,fill=orange!15] (0,4) rectangle (2,6);
\draw[orange!70!black,fill=orange!15] (0,6) rectangle (2,8);
\draw[orange!70!black,fill=orange!15] (2,0) rectangle (4,2);
\draw[orange!70!black,fill=orange!15] (2,2) rectangle (4,4);
\draw[orange!70!black,fill=orange!15] (2,4) rectangle (4,6);
\draw[orange!70!black,fill=orange!15] (2,6) rectangle (4,8);
\draw[orange!70!black,fill=orange!15] (4,0) rectangle (6,2);
\draw[orange!70!black,fill=orange!15] (4,2) rectangle (6,4);
\draw[orange!70!black,fill=orange!15] (4,4) rectangle (6,6);
\fill[blue!20,opacity=.7] (0,0) -- (5,1) -- (3,7) -- (-2,6) -- cycle;
\draw[thick,blue!70!black] (0,0) -- (5,1) -- (3,7) -- (-2,6) -- cycle;
\fill[black] (-1,3) circle (2pt);
\fill[black] (-1,4) circle (2pt);
\fill[black] (-1,5) circle (2pt);
\fill[black] (-1,6) circle (2pt);
\fill[black] (0,0) circle (2pt);
\fill[black] (0,1) circle (2pt);
\fill[black] (0,2) circle (2pt);
\fill[black] (0,3) circle (2pt);
\fill[black] (0,4) circle (2pt);
\fill[black] (0,5) circle (2pt);
\fill[black] (0,6) circle (2pt);
\fill[black] (1,1) circle (2pt);
\fill[black] (1,2) circle (2pt);
\fill[black] (1,3) circle (2pt);
\fill[black] (1,4) circle (2pt);
\fill[black] (1,5) circle (2pt);
\fill[black] (1,6) circle (2pt);
\fill[black] (2,1) circle (2pt);
\fill[black] (2,2) circle (2pt);
\fill[black] (2,3) circle (2pt);
\fill[black] (2,4) circle (2pt);
\fill[black] (2,5) circle (2pt);
\fill[black] (2,6) circle (2pt);
\fill[black] (3,1) circle (2pt);
\fill[black] (3,2) circle (2pt);
\fill[black] (3,3) circle (2pt);
\fill[black] (3,4) circle (2pt);
\fill[black] (3,5) circle (2pt);
\fill[black] (3,6) circle (2pt);
\fill[black] (4,1) circle (2pt);
\fill[black] (4,2) circle (2pt);
\fill[black] (4,3) circle (2pt);
\fill[red!75!black] (0,0) circle (4pt);
\fill[red!75!black] (5,1) circle (4pt);
\fill[red!75!black] (3,7) circle (4pt);
\fill[red!75!black] (-2,6) circle (4pt);
\draw[->,very thick,red!75!black] (0,0) -- (5,1) node[below right] {$h_1$};
\draw[->,very thick,red!75!black] (0,0) -- (-2,6) node[above left] {$h_2$};

\end{tikzpicture}
\caption{$w=(1,27)$: no short relation. The boxes have total area $76$.}
\end{subfigure}\hfill
\begin{subfigure}[b]{.54\textwidth}
\centering
\begin{tikzpicture}[scale=0.27,font=\small]
\draw[gray!25] (-19,-3) grid (3,19);
\draw[orange!70!black,fill=orange!15] (-18,14) rectangle (-16,16);
\draw[orange!70!black,fill=orange!15] (-18,16) rectangle (-16,18);
\draw[orange!70!black,fill=orange!15] (-16,12) rectangle (-14,14);
\draw[orange!70!black,fill=orange!15] (-16,14) rectangle (-14,16);
\draw[orange!70!black,fill=orange!15] (-16,16) rectangle (-14,18);
\draw[orange!70!black,fill=orange!15] (-14,10) rectangle (-12,12);
\draw[orange!70!black,fill=orange!15] (-14,12) rectangle (-12,14);
\draw[orange!70!black,fill=orange!15] (-14,14) rectangle (-12,16);
\draw[orange!70!black,fill=orange!15] (-14,16) rectangle (-12,18);
\draw[orange!70!black,fill=orange!15] (-12,8) rectangle (-10,10);
\draw[orange!70!black,fill=orange!15] (-12,10) rectangle (-10,12);
\draw[orange!70!black,fill=orange!15] (-12,12) rectangle (-10,14);
\draw[orange!70!black,fill=orange!15] (-12,14) rectangle (-10,16);
\draw[orange!70!black,fill=orange!15] (-10,6) rectangle (-8,8);
\draw[orange!70!black,fill=orange!15] (-10,8) rectangle (-8,10);
\draw[orange!70!black,fill=orange!15] (-10,10) rectangle (-8,12);
\draw[orange!70!black,fill=orange!15] (-10,12) rectangle (-8,14);
\draw[orange!70!black,fill=orange!15] (-8,4) rectangle (-6,6);
\draw[orange!70!black,fill=orange!15] (-8,6) rectangle (-6,8);
\draw[orange!70!black,fill=orange!15] (-8,8) rectangle (-6,10);
\draw[orange!70!black,fill=orange!15] (-8,10) rectangle (-6,12);
\draw[orange!70!black,fill=orange!15] (-6,2) rectangle (-4,4);
\draw[orange!70!black,fill=orange!15] (-6,4) rectangle (-4,6);
\draw[orange!70!black,fill=orange!15] (-6,6) rectangle (-4,8);
\draw[orange!70!black,fill=orange!15] (-6,8) rectangle (-4,10);
\draw[orange!70!black,fill=orange!15] (-4,0) rectangle (-2,2);
\draw[orange!70!black,fill=orange!15] (-4,2) rectangle (-2,4);
\draw[orange!70!black,fill=orange!15] (-4,4) rectangle (-2,6);
\draw[orange!70!black,fill=orange!15] (-4,6) rectangle (-2,8);
\draw[orange!70!black,fill=orange!15] (-2,-2) rectangle (0,0);
\draw[orange!70!black,fill=orange!15] (-2,0) rectangle (0,2);
\draw[orange!70!black,fill=orange!15] (-2,2) rectangle (0,4);
\draw[orange!70!black,fill=orange!15] (-2,4) rectangle (0,6);
\draw[orange!70!black,fill=orange!15] (0,-2) rectangle (2,0);
\draw[orange!70!black,fill=orange!15] (0,0) rectangle (2,2);
\draw[orange!70!black,fill=orange!15] (0,2) rectangle (2,4);
\fill[blue!20,opacity=.7] (0,0) -- (1,1) -- (-15,17) -- (-16,16) -- cycle;
\draw[thick,blue!70!black] (0,0) -- (1,1) -- (-15,17) -- (-16,16) -- cycle;
\fill[black] (-15,15) circle (2pt);
\fill[black] (-15,16) circle (2pt);
\fill[black] (-14,14) circle (2pt);
\fill[black] (-14,15) circle (2pt);
\fill[black] (-13,13) circle (2pt);
\fill[black] (-13,14) circle (2pt);
\fill[black] (-12,12) circle (2pt);
\fill[black] (-12,13) circle (2pt);
\fill[black] (-11,11) circle (2pt);
\fill[black] (-11,12) circle (2pt);
\fill[black] (-10,10) circle (2pt);
\fill[black] (-10,11) circle (2pt);
\fill[black] (-9,9) circle (2pt);
\fill[black] (-9,10) circle (2pt);
\fill[black] (-8,8) circle (2pt);
\fill[black] (-8,9) circle (2pt);
\fill[black] (-7,7) circle (2pt);
\fill[black] (-7,8) circle (2pt);
\fill[black] (-6,6) circle (2pt);
\fill[black] (-6,7) circle (2pt);
\fill[black] (-5,5) circle (2pt);
\fill[black] (-5,6) circle (2pt);
\fill[black] (-4,4) circle (2pt);
\fill[black] (-4,5) circle (2pt);
\fill[black] (-3,3) circle (2pt);
\fill[black] (-3,4) circle (2pt);
\fill[black] (-2,2) circle (2pt);
\fill[black] (-2,3) circle (2pt);
\fill[black] (-1,1) circle (2pt);
\fill[black] (-1,2) circle (2pt);
\fill[black] (0,0) circle (2pt);
\fill[black] (0,1) circle (2pt);
\fill[red!75!black] (0,0) circle (4pt);
\fill[red!75!black] (1,1) circle (4pt);
\fill[red!75!black] (-15,17) circle (4pt);
\fill[red!75!black] (-16,16) circle (4pt);
\draw[->,very thick,red!75!black] (0,0) -- (1,1) node[below right] {$h_1$};
\draw[->,very thick,red!75!black] (0,0) -- (-16,16) node[above left] {$h_2$};

\end{tikzpicture}
\caption{$w=(1,31)$: the short relation $w_1+w_2\equiv0$. The boxes have total area $144$.}
\end{subfigure}
\caption{Two lattices with $m=32$, so that both fundamental parallelepipeds have area $\det\Lambda=32$, covered by boxes of side $s=2$. On the left, the batch has no short relation, the reduced basis $h_1=(5,1)$, $h_2=(-2,6)$ is long in every direction, and the parallelepiped is fat. On the right, the vector $(1,1)$ lies in $\Lambda$. Since a fundamental parallelepiped does not overlap its translate by a lattice vector, every fundamental parallelepiped of this lattice meets every line in direction $(1,1)$ in a segment of length at most $\sqrt2$. Here the parallelepiped is a strip of width $\sqrt2$, so a box of side $s$ shares an area of only $O(s)$ with it, while its own area is $s^2$, and the ratio between the area of the boxes and $\det\Lambda$ grows linearly with $s$.}\label{fig:thin}
\end{figure}

\begin{figure}[h]
\centering
\begin{tikzpicture}[font=\small,node distance=6mm and 6mm,
  box/.style={draw,rounded corners,fill=#1,align=center,minimum height=11mm,inner sep=4pt},
  box/.default=gray!8]
\node[box] (in) {$n$ items,\\capacity $t$};
\node[box=blue!8,right=of in] (grp) {group into strongly\\independent batches\\(\cref{sec:grouping})};
\node[box=orange!10,above right=2mm and 8mm of grp] (bat) {$\le n/k$ batches,\\each in $O(t)$ time\\(\cref{sec:cube,sec:tiling})};
\node[box=green!10,below right=2mm and 8mm of grp] (rem) {$n^{o(1)}$ distinct weights,\\concave updates\\(\cref{sec:classes})};
\node[box,right=8mm of grp,xshift=4.6cm] (out) {profile of all items,\\$\OPT=A[t]$};
\draw[->,thick] (in) -- (grp);
\draw[->,thick] (grp.east) -- (bat.west);
\draw[->,thick] (grp.east) -- (rem.west);
\draw[->,thick] (bat.east) -- (out);
\draw[->,thick] (rem.east) -- (out);
\end{tikzpicture}
\caption{Overview of the algorithm when $t$ is large compared with $n$. The batches and the remaining weight classes update the same profile, one after another, in any order.}\label{fig:pipeline}
\end{figure}
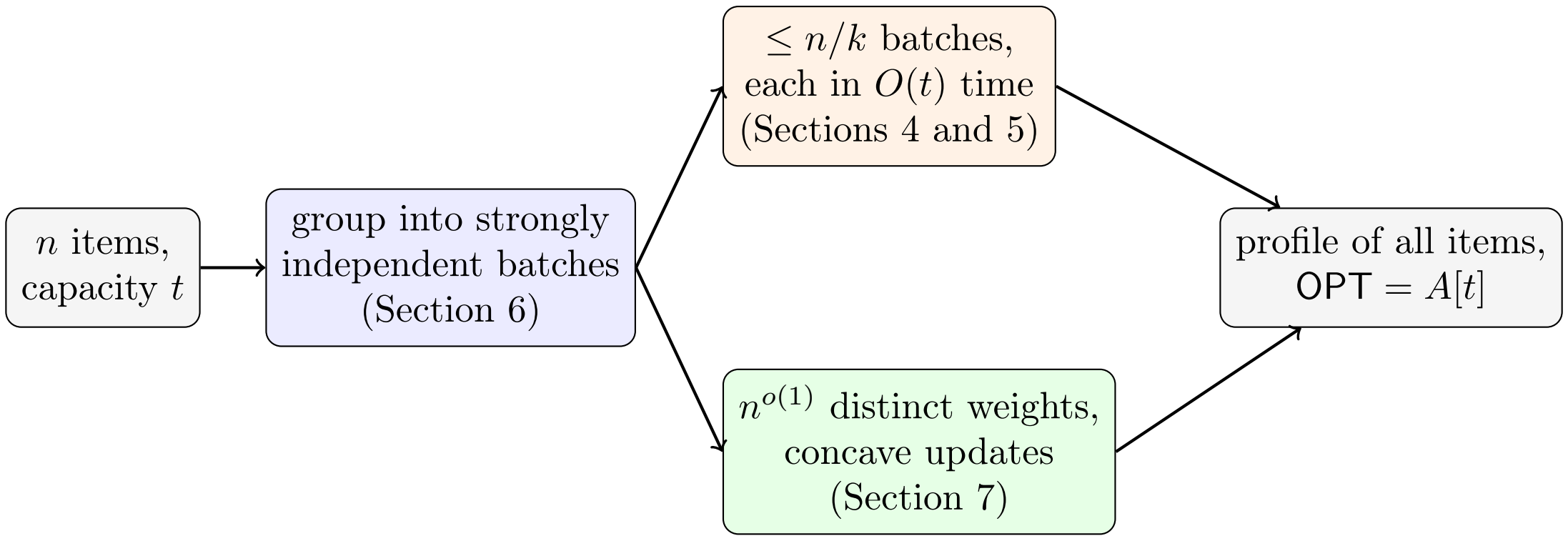

\Cref{fig:pipeline} summarizes the algorithm. If $t$ is small compared with $n$, a much simpler algorithm suffices: all weights lie in $\{1,\ldots,t\}$, so there are at most $t$ distinct weights, and adding the weight classes one by one with \cref{fact:concave} gives running time $O(n+t^2)\le O(n+nt/k)$. We put everything together in \cref{sec:main}.

\section{The Batch Update on a Single Cube}\label{sec:cube}

In this section, we extend the warm-up (\cref{lem:warmup}) from the grid to the actual capacities. Fix a profile $A$ and a batch of $k$ items with weight vector $w$ and profit vector $p$, and let $B$ be the result of the batch update~\eqref{eq:batch}. As in the warm-up, let $s\ge1$ be an integer, and let
\[
X=\{0,1,\ldots,s\}^k,\qquad Y=\{1,2,\ldots,s\}^k,\qquad v=(s+1)^k.
\]
Let $m$ be the smallest power of two larger than $t$, so that $t<m\le2t+2$. A \emph{cube} is described by an \emph{offset} $c\in\{0,1,\ldots,m-1\}$. For every point $x\in X$, its \emph{lifted capacity} is $u_x=c+\inner wx$, which we write as
\[
u_x=q_xm+r_x,\qquad 0\le r_x<m.
\]
We say that $x$ \emph{represents} the capacity $r_x$, and we call $q_x$ its \emph{block}. Since $m$ is a power of two, $q_x$ and $r_x$ are obtained from $u_x$ by a shift and a mask. We call a point $x$ \emph{valid} if $r_x\le t$. Only valid points represent entries of the profile; the other points represent residues in $\{t+1,\ldots,m-1\}$, which are not capacities.

For example, let $t=12$, so that $m=16$, and consider the batch with $w=(3,5)$, the grid with $s=2$, and the offset $c=10$. \Cref{tab:lift} lists the lifted capacities. The output $y=(2,2)$ represents the capacity $10$. Its four lower neighbors $(2,2)$, $(1,2)$, $(2,1)$, and $(1,1)$ all lie in block $1$, and they represent the capacities $10$, $7$, $5$, and $2$, which are exactly the capacities $10-\inner w\delta$ for the four subsets $\delta$ of the batch; all four subsets fit into capacity $10$. The output $y=(1,1)$ represents the capacity $2$. Its lower neighbors $(0,1)$, $(1,0)$, and $(0,0)$ lie in block $0$, and indeed none of the corresponding subsets, of weights $3$, $5$, and $8$, fits into capacity $2$. Only the choice $\delta=0$, that is, the neighbor $(1,1)$ itself, is feasible. Finally, the points $(1,0)$ and $(0,1)$ are not valid, since they represent $13$ and $15$, which exceed $t$.

\begin{table}[h]
\centering
\begin{tabular}{lccccccccc}
\toprule
$x$ & $(0,0)$ & $(1,0)$ & $(2,0)$ & $(0,1)$ & $(1,1)$ & $(2,1)$ & $(0,2)$ & $(1,2)$ & $(2,2)$\\
\midrule
$u_x=10+3x_1+5x_2$ & $10$ & $13$ & $16$ & $15$ & $18$ & $21$ & $20$ & $23$ & $26$\\
block $q_x$ & $0$ & $0$ & $1$ & $0$ & $1$ & $1$ & $1$ & $1$ & $1$\\
capacity $r_x$ & $10$ & $13$ & $0$ & $15$ & $2$ & $5$ & $4$ & $7$ & $10$\\
valid & yes & no & yes & no & yes & yes & yes & yes & yes\\
\bottomrule
\end{tabular}
\caption{Lifted capacities of the cube with $w=(3,5)$, $s=2$, offset $c=10$, and $m=16$ (for $t=12$).}\label{tab:lift}
\end{table}

The following lemma shows that the block indices capture the feasibility of subsets exactly.

\begin{lemma}[Block filter]\label{lem:filter}
Let $y\in Y$ be valid, let $\delta\in\{0,1\}^k$, and let $x=y-\delta$. Then $\inner w\delta\le r_y$ if and only if $q_x=q_y$. Moreover, in this case $x$ is valid and $r_x=r_y-\inner w\delta$.
\end{lemma}
\begin{proof}
Notice that $u_y-u_x=\inner w{y-x}=\inner w\delta\ge0$. Suppose first that $q_x=q_y$. Then
\begin{align*}
r_y-r_x&=(u_y-q_ym)-(u_x-q_xm)\\
&=u_y-u_x &&\text{(since $q_x=q_y$)}\\
&=\inner w\delta,
\end{align*}
and since $r_x\ge0$ we obtain $\inner w\delta=r_y-r_x\le r_y$. Conversely, suppose that $\inner w\delta\le r_y$. Then
\begin{align*}
u_x&=u_y-\inner w\delta\\
&\ge u_y-r_y &&\text{(since $\inner w\delta\le r_y$)}\\
&=q_ym,
\end{align*}
and $u_x\le u_y<(q_y+1)m$. Hence $u_x$ lies in the block $[q_ym,(q_y+1)m)$, that is, $q_x=q_y$. In both cases we have shown $r_x=r_y-\inner w\delta\le r_y\le t$, so $x$ is valid.
\end{proof}

By \cref{lem:filter}, for a valid output $y\in Y$, the subsets $\delta$ that are feasible at capacity $r_y$ correspond exactly to the lower neighbors $x=y-\delta$ of $y$ in the same block, and each of them contributes $A[r_x]+\inner p\delta$. Therefore
\begin{equation}\label{eq:cube}
B[r_y]=\max\big\{A[r_x]+\inner p{y-x}\ :\ x\in X,\ y-x\in\{0,1\}^k,\ q_x=q_y\big\}.
\end{equation}
This is the grid update~\eqref{eq:grid} with one additional condition, which we implement with one more mask.

\begin{lemma}[Cube update]\label{lem:cube}
Suppose that $v\le\lambda^{1/4}$. After a preprocessing step that depends only on $k$ and $s$ and takes $O(kv^2)$ time, and a preprocessing step for the batch that takes $O(kv)$ time, the following holds. Given the profile $A$ and an offset $c$, the values $B[r_y]$ for all valid $y\in Y$ can be computed in $O(v)$ time.
\end{lemma}
\begin{proof}
The preprocessing step for $k$ and $s$ computes the masks $N_x=\{y\in Y:y-x\in\{0,1\}^k\}$ for all $x\in X$, exactly as in \cref{lem:warmup}. The preprocessing step for the batch computes $\inner wx$ and $\phi(x)=\inner px$ for every $x\in X$, in $O(kv)$ time.

Given an offset $c$, we compute $u_x$, $q_x$, and $r_x$ for all $x\in X$ in $O(v)$ time. Notice that
\[
0\le q_x\le\frac{u_x}{m}=\frac{c+\inner wx}{m}<1+ks,
\]
since $c<m$, $w_i\le t<m$, and $x_i\le s$. For every block index $q$ that occurs, we build the mask $Y_q=\{y\in Y:\ y\text{ is valid and }q_y=q\}$. This takes $O(v)$ time, since we only touch the at most $v$ indices that occur.

For every valid input $x$, define the reduced value $\eta(x)=A[r_x]-\phi(x)$. Exactly as in the warm-up, for every pair $x,y$ in~\eqref{eq:cube},
\begin{align*}
A[r_x]+\inner p{y-x}&=A[r_x]-\phi(x)+\phi(y) &&\text{(linearity of the inner product)}\\
&=\eta(x)+\phi(y).
\end{align*}
By \cref{lem:filter}, only valid inputs appear in~\eqref{eq:cube}. Every entry of $A$ is at most $\sum_ip_i<2^{\lambda/2}$, so, exactly as in the proof of \cref{lem:warmup}, the reduced values can be turned into distinct keys that fit in a word, and we sort the valid inputs in decreasing order of $\eta$ using \cref{fact:fusion}, in $O(v)$ time. We then scan them in this order, maintaining the mask $U$ of valid outputs that are not settled yet, initially $U=\bigcup_qY_q$. For an input $x$, we compute
\[
Z=N_x\cap Y_{q_x}\cap U,
\]
set $B[r_y]=\eta(x)+\phi(y)$ for every $y\in Z$, and remove $Z$ from $U$.

The input that settles an output $y$ is the first input in the sorted order that satisfies $y-x\in\{0,1\}^k$ and $q_x=q_y$. Such an input exists, since $x=y$ qualifies. By the choice of the order and by~\eqref{eq:cube}, the assigned value is $B[r_y]$. The scan takes $O(1)$ time per input plus $O(1)$ time per settled output, which is $O(v)$ in total.
\end{proof}

Two outputs of the same cube, or of different cubes, may represent the same capacity. This is harmless: by~\eqref{eq:cube}, all of them compute the same value $B[r]$ from the same profile $A$. More generally, different cubes do not interact. A cube reads only entries of the old profile $A$ and writes only entries of the new profile $B$, and \cref{lem:filter,lem:cube} concern a single cube with a single offset. In particular, the blocks $q_x$ of one cube are unrelated to the blocks of another cube, and the cubes can be processed independently and in any order. What remains is to choose the offsets so that every capacity in $\{0,\ldots,t\}$ is represented by an output of some cube, while the total number of points of all cubes is $O(t)$. This is the subject of the next section.

\begin{remark}[Recovering a solution]\label{rem:witness}
When an output $y$ is settled by an input $x$, the subset $\delta=y-x$ is an optimal choice of the batch at capacity $r_y$. Storing $r_x$ and $\delta$ (one word, given a table of the $2^k$ subsets) next to $B[r_y]$ lets us recover an optimal set of items by backtracking, in the same way as in Bellman's algorithm.
\end{remark}

\section{Tiling the Capacities with Cubes}\label{sec:tiling}

In this section, we choose the offsets of the cubes. We keep the notation of \cref{sec:cube}: a batch with weight vector $w$ and profit vector $p$, the power of two $t<m\le2t+2$, the grid $X=\{0,\ldots,s\}^k$ with outputs $Y=\{1,\ldots,s\}^k$, and $v=(s+1)^k$. Throughout this section, we assume $s\ge k$.

\subsection{The Lattice of a Batch}
Consider the group homomorphism $\psi:\Z^k\to\Z_m$ with $\psi(x)=\inner wx\bmod m$. As in \cref{sec:overview}, we label every integer point $z\in\Z^k$ with $\psi(z)$. A point $x$ of a cube with offset $c$ represents the capacity $(c+\psi(x))\bmod m$. In particular, for $o\in\Z^k$, the point $x$ of the cube with offset $\psi(o)$ represents $\psi(o+x)$, the label of $o+x$, so this cube is the window $o+X$ of the labelled grid (see \cref{fig:labels}). Two integer points have the same label exactly when their difference lies in the kernel of $\psi$,
\[
\Lambda=\big\{x\in\Z^k:\ \inner wx\equiv0\pmod m\big\}.
\]
Let $g=\gcd(m,w_1,\ldots,w_k)$ and $m'=m/g$. The image of $\psi$ consists of the multiples of $g$ modulo $m$, so it has $m'$ elements, and hence $\Lambda$ is a full-rank lattice with $\det\Lambda=|\Z^k/\Lambda|=m'$. In the typical case, some weight is odd, so that $g=1$, $m'=m$, and every residue modulo $m$ is of the form $\psi(x)$. If all weights are even, then $g>1$ and only the multiples of $g$ are of this form. For example, for $m=16$ and $w=(2,6)$ we have $g=2$, every point of a cube with offset $c$ represents a capacity of the same parity as $c$, and the lattice $\Lambda$ has determinant $8$. We handle this case by using $g$ offsets that differ by $0,1,\ldots,g-1$ (see \cref{sec:cover}).

\begin{lemma}[An explicit basis]\label{lem:basis}
A basis of $\Lambda$ with entries in $\{-m',\ldots,m'\}$ can be computed in $O(k+\log m)$ time.
\end{lemma}
\begin{proof}
Since $m$ is a power of two, so is $g$, and at least one of the numbers $w_i/g$ is odd; otherwise $2g$ would divide $m$ and all the weights. Rename the coordinates so that $w_1/g$ is odd, and let $\tau$ be the inverse of $w_1/g$ modulo $m'$, which exists since $m'$ is a power of two. It can be computed with the extended Euclidean algorithm in $O(\log m)$ time. Consider the vectors
\[
h_1=m'e_1,\qquad h_i=e_i-\tau_ie_1\quad\text{for }2\le i\le k,\qquad\text{where }\tau_i=\Big(\tau\cdot\frac{w_i}{g}\Big)\bmod m'.
\]
Every $h_i$ lies in $\Lambda$. Indeed, $\inner w{h_1}=m'w_1=m\cdot(w_1/g)\equiv0\pmod m$, and for $i\ge2$,
\begin{align*}
w_1\tau_i&=g\cdot\frac{w_1}{g}\cdot \tau_i\\
&\equiv g\cdot\frac{w_i}{g}\pmod{gm'} &&\text{(since $\tfrac{w_1}{g}\tau_i\equiv\tfrac{w_i}{g}\pmod{m'}$)}\\
&=w_i,
\end{align*}
so $\inner w{h_i}=w_i-\tau_iw_1\equiv0\pmod m$, since $gm'=m$. The matrix with columns $h_1,\ldots,h_k$ is triangular with determinant $m'=\det\Lambda$. Hence the vectors generate a sublattice of $\Lambda$ of index one, that is, they form a basis of $\Lambda$.
\end{proof}

\subsection{Fat Fundamental Parallelepipeds}\label{sec:fat}
The geometry of the tiling depends on how short the nonzero vectors of $\Lambda$ are. A short nonzero vector $z\in\Lambda$ is a linear relation $\inner wz\equiv0\pmod m$ with small integer coefficients. We fix the threshold
\[
\rho=2^{2k+3}k^2s.
\]

\begin{definition}[Strong independence]\label{def:indep}
A batch is \emph{strongly independent} if no nonzero vector $z\in\Lambda$ satisfies $\|z\|_\infty\le\rho$. Equivalently, there are no integers $z_1,\ldots,z_k$, not all zero, with $|z_i|\le\rho$ for every $i$ and $\sum_iz_iw_i\equiv0\pmod m$.
\end{definition}

Notice that the weights of a strongly independent batch are pairwise distinct, since two equal weights $w_i=w_j$ give the relation $e_i-e_j\in\Lambda$.

For example, for $m=32$ the batch with $w=(1,31)$ is not strongly independent for any $\rho\ge1$, since $w_1+w_2\equiv0\pmod{32}$ gives the vector $(1,1)\in\Lambda$ (see \cref{fig:thin}). The specific value of $\rho$ is chosen so that the bound in the proof of the next lemma is at most $\eps$, defined below. Elsewhere, we only use that $\rho=2^{O(k)}s$, which controls the running time of the grouping in \cref{sec:grouping}.

We now define fatness formally. For a basis $H$ of $\Lambda$, every point $x\in\R^k$ can be written as $x=Hz$, where the vector $z=H^{-1}x$ holds the \emph{coordinates} of $x$ in the basis $H$. The fundamental parallelepiped $H[0,1]^k$ consists of the points whose coordinates lie in $[0,1]$. If $\xi$ is a vector with $\|\xi\|_\infty\le s$, then moving from $x$ to $x+\xi$ changes the coordinates by $H^{-1}\xi$, whose entries are at most $s\|H^{-1}\|_\infty$ in absolute value. Let
\[
\eps=\frac1{4k}.
\]
We call the basis $H$ \emph{fat} if $s\|H^{-1}\|_\infty\le\eps$. In words, a step of length at most $s$ changes every coordinate by at most $\eps$. Hence, every point within distance $s$ of the parallelepiped has coordinates in $[-\eps,1+\eps]$, which is the property that we use in \cref{sec:cover}. For example, for $w=(1,27)$ and $m=32$, the basis $h_1=(5,1)$, $h_2=(-2,6)$ of \cref{fig:lattice} has
\[
H^{-1}=\frac1{32}\begin{pmatrix}6&2\\-1&5\end{pmatrix},\qquad \|H^{-1}\|_\infty=\frac14,
\]
while the basis $h_1=(1,1)$, $h_2=(-16,16)$ of the right part of \cref{fig:thin} has $\|H^{-1}\|_\infty=1$, which is four times larger, although both lattices have the same determinant. (In such small examples, neither basis satisfies $s\|H^{-1}\|_\infty\le\eps$; fatness is meaningful when the basis vectors are much longer than $s$, which is guaranteed by the next lemma.)

We show that a suitably reduced basis of the lattice of a strongly independent batch is fat. For a basis $H$ with columns $h_1,\ldots,h_k$, let $h_1^*,\ldots,h_k^*$ be its Gram-Schmidt orthogonalization. Then $H=QDT$, where $Q$ is orthogonal, $D$ is diagonal with $D_{ii}=\|h_i^*\|_2$, and $T$ is upper triangular with ones on its diagonal. We call the basis \emph{LLL-reduced} if $|T_{ij}|\le1/2$ for all $i<j$, and $\|h_{i+1}^*\|_2^2\ge\frac12\|h_i^*\|_2^2$ for all $i<k$. The second condition is weaker than the condition of Lov\'asz used by the LLL algorithm~\cite{lenstra1982factoring}, which implies it; we only use the two conditions above. Intuitively, the first condition says that every basis vector is almost orthogonal to the previous ones, and the second condition says that the lengths $\|h_i^*\|_2$ of the orthogonalized vectors do not decrease too quickly. For example, in dimension two, the basis $h_1=(5,1)$, $h_2=(-2,6)$ is LLL-reduced, while the basis $h_1=(5,1)$, $h_2=(3,7)=h_1+(-2,6)$ of the same lattice is not, since $T_{12}=\inner{h_1}{h_2}/\|h_1\|_2^2=22/26>1/2$.

\begin{fact}[\cite{lenstra1982factoring}]\label{fact:lll}
Given a basis of a lattice $\Lambda\subseteq\Z^k$ whose entries have at most $\beta$ bits, an LLL-reduced basis of $\Lambda$ can be computed in time polynomial in $k$ and $\beta$.
\end{fact}

\begin{lemma}[Fatness]\label{lem:fat}
Let $H$ be an LLL-reduced basis of the lattice $\Lambda$ of a strongly independent batch. Then $H$ is fat, that is,
\[
s\,\|H^{-1}\|_\infty\le\eps.
\]
Moreover, every entry of $H$ is at most $2^{k/2}m'$ in absolute value.
\end{lemma}
\begin{proof}
Write $H=QDT$ as above, so that $H^{-1}=T^{-1}D^{-1}Q^\top$ and
\[
\|H^{-1}\|_\infty\le\|T^{-1}\|_\infty\cdot\|D^{-1}\|_\infty\cdot\|Q^\top\|_\infty.
\]
We bound the three factors separately.

\emph{The factor $Q^\top$.} Every row of $Q^\top$ is a unit vector in the Euclidean norm, so the sum of the absolute values of its entries is at most $\sqrt k$. Hence $\|Q^\top\|_\infty\le\sqrt k$.

\emph{The factor $D^{-1}$.} The first column $h_1$ of $H$ is a nonzero vector of $\Lambda$, so by strong independence,
\[
D_{11}=\|h_1\|_2\ge\|h_1\|_\infty>\rho.
\]
By the second property of LLL-reduced bases, $D_{i+1,i+1}^2\ge\frac12D_{ii}^2$ for every $i<k$, and therefore
\begin{align*}
D_{ii}&\ge2^{-(i-1)/2}D_{11}\\
&>2^{-k/2}\rho &&\text{(since $i\le k$ and $D_{11}>\rho$)}.
\end{align*}
Hence $\|D^{-1}\|_\infty=\max_i1/D_{ii}<2^{k/2}/\rho$.

\emph{The factor $T^{-1}$.} Let $V=T^{-1}$, which is also upper triangular with ones on its diagonal. From $TV=I$ we get, for $i<j$, $V_{ij}=-\sum_{i<l\le j}T_{il}V_{lj}$. We show $|V_{ij}|\le(3/2)^{j-i}$ by induction on $j-i$; the case $j=i$ is clear. For $i<j$,
\begin{align*}
|V_{ij}|&\le\sum_{i<l\le j}|T_{il}|\,|V_{lj}|\\
&\le\frac12\sum_{i<l\le j}\Big(\frac32\Big)^{j-l} &&\text{(since $|T_{il}|\le\tfrac12$, and by induction)}\\
&=\frac12\cdot\frac{(3/2)^{j-i}-1}{1/2}\\
&\le\Big(\frac32\Big)^{j-i}.
\end{align*}
Therefore every row sum of $|V|$ is at most $\sum_{l=0}^{k-1}(3/2)^l\le2(3/2)^k\le2^{k+1}$.

Combining the three bounds,
\begin{align*}
s\,\|H^{-1}\|_\infty&<s\cdot2^{k+1}\cdot\frac{2^{k/2}}{\rho}\cdot\sqrt k\\
&=\frac{2^{3k/2+1}\sqrt k\,s}{2^{2k+3}k^2s} &&\text{(definition of $\rho$)}\\
&=\frac{1}{2^{k/2+2}k^{3/2}}\\
&\le\frac1{4k}.
\end{align*}
For the second claim, recall that $\prod_iD_{ii}=|\det H|=m'$. Each factor is at least $2^{-k/2}\rho\ge1$, as shown above, so every $D_{ii}$ is at most $m'$. For every column, $h_i=\sum_{j\le i}T_{ji}h_j^*$ with $|T_{ji}|\le\frac12$ for $j<i$, so
\begin{align*}
\|h_i\|_2^2&=D_{ii}^2+\sum_{j<i}T_{ji}^2D_{jj}^2 &&\text{(the vectors $h_j^*$ are orthogonal)}\\
&\le D_{ii}^2+\frac14\sum_{j<i}2^{i-j}D_{ii}^2 &&\text{(since $D_{jj}^2\le2^{i-j}D_{ii}^2$)}\\
&\le2^{i-1}D_{ii}^2\\
&\le2^km'^2.
\end{align*}
Hence every entry of $H$ is at most $2^{k/2}m'$ in absolute value.
\end{proof}

\subsection{Covering the Fundamental Parallelepiped}\label{sec:cover}
Let $H$ be an LLL-reduced basis of $\Lambda$, and let $P=H[0,1]^k$ be its closed fundamental parallelepiped. For a point $o\in s\Z^k$, let $C_o=o+[0,s]^k$ be the closed \emph{box} of side $s$ with origin $o$. We use the word box, rather than cube, to distinguish this geometric set from the cubes of \cref{sec:cube}, which are grids with offsets. Let
\[
\mathcal{O}=\big\{o\in s\Z^k:\ C_o\cap P\neq\emptyset\big\}
\]
be the set of origins of the boxes that meet $P$. For $o\in \mathcal{O}$ and $j\in\{0,1,\ldots,g-1\}$, we use the cube of \cref{sec:cube} with offset
\[
c_{o,j}=(j+\inner wo)\bmod m.
\]
In this cube, a point $x\in X$ has lifted capacity $c_{o,j}+\inner wx$, so it represents the capacity $(j+\inner w{o+x})\bmod m=(j+\psi(o+x))\bmod m$. For $j=0$, this is the label of $o+x$; the offset $c_{o,0}=\psi(o)$ is chosen exactly so that the cube is the window $o+X$ of the labelled grid. In other words, the point $x$ of this cube plays the role of the integer point $o+x$, and the cube with offset $c_{o,j}$ handles the translated grid $o+X$: its inputs are the points of $o+X=o+\{0,\ldots,s\}^k$ and its outputs are the points of $o+Y=o+\{1,\ldots,s\}^k$. When $g=1$, we only use $j=0$. When $g>1$, the $g$ offsets $c_{o,0},\ldots,c_{o,g-1}$ handle the same translated grid, with the capacities shifted by $0,1,\ldots,g-1$.

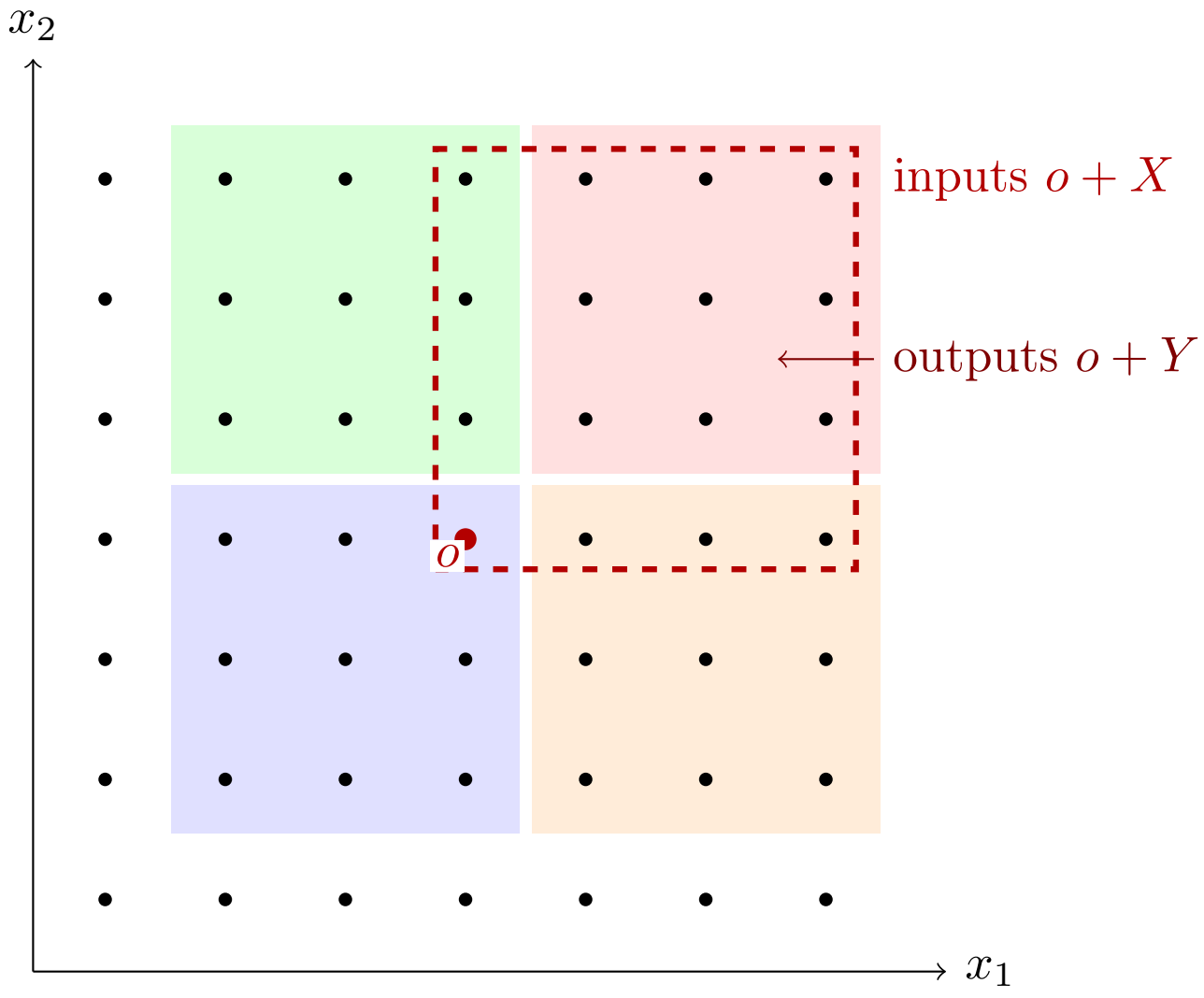
\begin{figure}[h]
\centering
\begin{tikzpicture}[font=\small,scale=.85]
\foreach \ox/\oy/\col in {0/0/blue!12,3/0/orange!15,0/3/green!15,3/3/red!12}{
  \fill[\col] (\ox+.55,\oy+.55) rectangle (\ox+3.45,\oy+3.45);
}
\foreach \x in {0,...,6}\foreach \y in {0,...,6}{\fill[black] (\x,\y) circle (1.6pt);}
\draw[very thick,dashed,red!70!black] (2.75,2.75) rectangle (6.25,6.25);
\fill[red!70!black] (3,3) circle (2.6pt) node[below left,fill=white,inner sep=1pt] {$o$};
\node[red!70!black,anchor=west] at (6.4,6) {inputs $o+X$};
\node[red!50!black,anchor=west] at (6.4,4.5) {outputs $o+Y$};
\draw[->,red!50!black] (6.4,4.5) -- (5.6,4.5);
\draw[->] (-.6,-.6) -- (7,-.6) node[right] {$x_1$};
\draw[->] (-.6,-.6) -- (-.6,7) node[above] {$x_2$};
\end{tikzpicture}
\caption{Translated grids for $k=2$ and $s=3$. The shaded blocks are the output sets $o+Y$ of four origins $o\in3\Z^2$; they partition the integer points. The input set $o+X$ of the cube with origin $o=(3,3)$ (dashed) additionally contains the points of the lower-left layer, which are outputs of neighboring cubes.}\label{fig:tiles}
\end{figure}

The output sets $o+Y$ for $o\in s\Z^k$ partition $\Z^k$: every integer point $z$ lies in $o+Y$ for exactly one $o\in s\Z^k$, namely $o_i=s\lfloor(z_i-1)/s\rfloor$ for every $i$. The input set $o+X$ contains, in addition, the layer of points of $o+\{0,\ldots,s\}^k$ with some coordinate equal to $o_i$, which belong to the outputs of neighboring cubes (see \cref{fig:tiles}). These extra inputs are needed, since the lower neighbors of the outputs on the boundary of $o+Y$ lie in this layer.

\begin{lemma}[Covering]\label{lem:cover}
For a strongly independent batch, the following hold.
\begin{enumerate}[label=(\alph*)]
\item Every capacity $r\in\{0,1,\ldots,m-1\}$ is represented by an output $y\in Y$ of the cube with offset $c_{o,j}$, for some $o\in \mathcal{O}$ and $j\in\{0,\ldots,g-1\}$.
\item $|\mathcal{O}|\le e^{1/2}m'/s^k$, and the total number of points of all cubes satisfies $g\,|\mathcal{O}|\,v\le e^{3/2}m$.
\end{enumerate}
\end{lemma}
\begin{proof}
(a) Let $j=r\bmod g$. Since $r-j$ is a multiple of $g$, it lies in the image of $\psi$, so there is $z\in\Z^k$ with $\inner wz\equiv r-j\pmod m$. Let $z'=z-H\lfloor H^{-1}z\rfloor$. Then $z'-z\in\Lambda$, so $\inner w{z'}\equiv r-j\pmod m$, and $z'\in H[0,1)^k\subseteq P$. Since $z'$ is an integer point, there is a unique $o\in s\Z^k$ with $z'-o\in Y=\{1,\ldots,s\}^k$, namely $o_i=s\lfloor(z'_i-1)/s\rfloor$ for every $i$. Then $z'\in C_o\cap P$, so $o\in \mathcal{O}$, and $y=z'-o\in Y$ represents the capacity
\begin{align*}
(c_{o,j}+\inner wy)\bmod m&=(j+\inner w{o+y})\bmod m\\
&=(j+\inner w{z'})\bmod m\\
&=r &&\text{(since $\inner w{z'}\equiv r-j\pmod m$)}.
\end{align*}

(b) Every box $C_o$ with $o\in \mathcal{O}$ contains a point of $P$, so it lies within $\|\cdot\|_\infty$-distance $s$ of $P$. That is, $C_o\subseteq P+[-s,s]^k$. Every point of $P+[-s,s]^k$ can be written as $Hz+\xi$ with $z\in[0,1]^k$ and $\|\xi\|_\infty\le s$, and
\begin{align*}
\|H^{-1}(Hz+\xi)-z\|_\infty&=\|H^{-1}\xi\|_\infty\\
&\le\|H^{-1}\|_\infty\,s\\
&\le\eps &&\text{(\cref{lem:fat})}.
\end{align*}
Hence $P+[-s,s]^k\subseteq H[-\eps,1+\eps]^k$, a set of volume $(1+2\eps)^k\det\Lambda$. The boxes $C_o$ have disjoint interiors, so
\begin{align*}
|\mathcal{O}|\,s^k&\le(1+2\eps)^k\,m'\\
&\le e^{2\eps k}\,m'\\
&=e^{1/2}\,m' &&\text{(since $\eps=1/(4k)$)}.
\end{align*}
Finally,
\begin{align*}
g\,|\mathcal{O}|\,v&\le g\cdot\frac{e^{1/2}m'}{s^k}\cdot(s+1)^k\\
&=e^{1/2}m\Big(1+\frac1s\Big)^k &&\text{(since $gm'=m$)}\\
&\le e^{1/2}m\,e^{k/s}\\
&\le e^{3/2}m &&\text{(since $s\ge k$)}.
\end{align*}
The factor $(1+1/s)^k=v/s^k$ accounts for the fact that a cube has $s+1$ points per side, while the boxes have side $s$; it is at most $e$ because $s\ge k$.
\end{proof}

\Cref{lem:cover} shows that running the cube update of \cref{lem:cube} on all $g|\mathcal{O}|$ cubes computes every entry of $B$ in total time $O(m)=O(t)$. It remains to list the set $\mathcal{O}$ within the same time. A volume argument alone does not give an algorithm, so we list $\mathcal{O}$ by a graph search.

\subsection{Listing the Cubes}

\begin{lemma}[Connectivity]\label{lem:connected}
Call two origins $o,o'\in s\Z^k$ adjacent if $o-o'=\pm se_i$ for some $i$. Then the set $\mathcal{O}$ is connected under this adjacency, and $0\in \mathcal{O}$.
\end{lemma}
\begin{proof}
Clearly $0\in \mathcal{O}$, since $0\in C_0\cap P$. Let $o,o'\in \mathcal{O}$, and pick points $z\in C_o\cap P$ and $z'\in C_{o'}\cap P$. The segment from $z$ to $z'$ lies in $P$, since $P$ is convex. Every point $\zeta$ of the segment lies in some box $C_{o''}$, and all such boxes meet $P$, so their origins lie in $\mathcal{O}$. Walking along the segment from $z$ to $z'$, consecutive boxes share a point of the segment. It therefore suffices to show that the origins of all boxes containing a common point $\zeta$ are connected among themselves. Such an origin $o''$ satisfies $o''_i=\zeta_i-s$ or $o''_i=\zeta_i$ in every coordinate $i$ in which $\zeta_i$ is a multiple of $s$, and $o''_i=s\lfloor\zeta_i/s\rfloor$ in every other coordinate. These origins form a subcube of the hypercube, which is connected under changing one coordinate at a time, that is, under adjacency.
\end{proof}

\begin{lemma}[Listing]\label{lem:list}
There is an absolute constant $a\ge1$ such that, for a strongly independent batch with $k\le\lambda$, the set $\mathcal{O}$ can be listed in time
\[
O\big(m+|\mathcal{O}|\,2^{ak}+\mathrm{poly}(k,\log m)\big),
\]
using $O(m+k|\mathcal{O}|+\mathrm{poly}(k,\log m))$ words of memory.
\end{lemma}
\begin{proof}
We compute the basis of \cref{lem:basis} and reduce it with the LLL algorithm (\cref{fact:lll}) in $\mathrm{poly}(k,\log m)$ time. By \cref{lem:fat}, the entries of the reduced basis $H$ have $O(k+\log m)$ bits. Every $o\in \mathcal{O}$ satisfies $o\in P+[-s,s]^k$, so its entries are at most $k2^{k/2}m'+s$ in absolute value, and they also have $O(k+\log m)$ bits.

\emph{Testing an origin.} An origin $o$ belongs to $\mathcal{O}$ exactly when the polytope
\begin{equation}\label{eq:poly}
R_o=\big\{z\in\R^k:\ 0\le z\le\one,\ \ o\le Hz\le o+s\one\big\}
\end{equation}
is nonempty, where $\one$ is the all-ones vector and the inequalities are coordinatewise. The polytope $R_o$ is bounded and defined by $4k$ inequalities. If it is nonempty, then it has a vertex, at which $k$ of the inequalities with linearly independent normals are tight. We enumerate all $\binom{4k}{k}\le2^{4k}$ choices of $k$ inequalities, solve the corresponding linear system when it is nonsingular, and test the solution against all $4k$ inequalities. We solve each system by fraction-free Gaussian elimination. All numbers involved are determinants of $k\times k$ matrices with entries of $O(k+\log m)$ bits, so they have $O(k^2+k\log m+k\log k)$ bits, that is, $O(k)$ words, since $k\le\lambda$ and $\log m\le\lambda$. Hence each system costs $\mathrm{poly}(k)$ word operations, and testing one origin costs $2^{4k}\mathrm{poly}(k)\le2^{ak}$ time for a suitable constant $a$.

\emph{The search.} We run a breadth-first search over origins, starting from $0\in \mathcal{O}$. When we visit an origin $o\in \mathcal{O}$, we consider its $2k$ adjacent origins, and every one that belongs to $\mathcal{O}$ and has not been seen before is added to the queue. By \cref{lem:connected}, this visits exactly the set $\mathcal{O}$, and it tests at most $2k|\mathcal{O}|$ origins.

\emph{Detecting repeated origins.} We keep an array of $m$ buckets, where an origin $o$ is stored in the bucket with index $\psi(o)=\inner wo\bmod m$. If $o,o'\in \mathcal{O}$ lie in the same bucket, then $o-o'\in\Lambda$, so $H^{-1}(b-o')$ is an integer vector. As shown in the proof of \cref{lem:cover}, $H^{-1}o$ and $H^{-1}o'$ lie in $[-\eps,1+\eps]^k$, so every coordinate of $H^{-1}(b-o')$ lies in $[-1-2\eps,1+2\eps]\subseteq(-2,2)$, that is, in $\{-1,0,1\}$. Since $H$ is invertible, every bucket therefore contains at most $3^k$ origins of $\mathcal{O}$, and checking whether an origin was seen takes $O(k3^k)$ time. The array is allocated once in $O(m)$ time and is cleared after the search by revisiting the stored origins.

The total time is $O(m)$ for the buckets, plus $2k|\mathcal{O}|$ tests and lookups of $2^{ak}$ time each after enlarging $a$, plus the one-time basis computation.
\end{proof}

We now combine the lemmas of this section with \cref{lem:cube}. Recall that $s\ge k$.

\begin{lemma}[Fast batch update]\label{lem:fastbatch}
Let $a$ be the constant of \cref{lem:list}, and suppose that $s\ge\max\{k,2^{a+1}\}$, $v=(s+1)^k\le\lambda^{1/4}$, and $k\le\lambda$. After a preprocessing step that depends only on $k$ and $s$ and takes $O(kv^2)$ time, the batch update~\eqref{eq:batch} of a strongly independent batch can be performed in time
\[
O\big(t+kv+\mathrm{poly}(k,\log t)\big).
\]
\end{lemma}
\begin{proof}
We list $\mathcal{O}$ using \cref{lem:list}. Since $s\ge2^{a+1}$, we have $s^k\ge2^{(a+1)k}$, and therefore, by \cref{lem:cover}(b),
\begin{align*}
|\mathcal{O}|\,2^{ak}&\le\frac{e^{1/2}m'}{s^k}\cdot2^{ak}\\
&\le e^{1/2}m'\,2^{-k}\\
&=O(m).
\end{align*}
Hence listing $\mathcal{O}$ takes $O(m+\mathrm{poly}(k,\log m))$ time. We perform the preprocessing of the batch for \cref{lem:cube} in $O(kv)$ time, and then run the cube update of \cref{lem:cube} for every $o\in \mathcal{O}$ and every $j\in\{0,\ldots,g-1\}$, with offset $c_{o,j}$. Computing all offsets takes $O(k|\mathcal{O}|+g|\mathcal{O}|)=O(m)$ time, since $\inner wo$ is computed once for every origin. Each run takes $O(v)$ time, so by \cref{lem:cover}(b) all runs take $O(g|\mathcal{O}|v)=O(m)$ time. Every run writes correct values of $B$, and by \cref{lem:cover}(a) every capacity $r\le t$ is represented by an output of some run, so every entry of $B$ is written. Finally, $m\le2t+2$.
\end{proof}

\Cref{lem:fastbatch} is the heart of our algorithm: the cost of a strongly independent batch of $k$ items is $O(t)$, as for a single item in Bellman's algorithm.

\section{Finding Strongly Independent Batches}\label{sec:grouping}

Strong independence (\cref{def:indep}) is a strong requirement: it rules out every linear relation among the weights with coefficients of absolute value at most $\rho$. In this section, we show that it is nevertheless easy to satisfy, as long as the items have many distinct weights. The reason is that a short relation involving a new weight pins this weight down to few residues modulo $m$.

Throughout this section, $k$, $s$, $\rho=2^{2k+3}k^2s$, and the power of two $t<m\le2t+2$ are fixed. We extend \cref{def:indep} to shorter lists: a list of weights $w_1,\ldots,w_j$ with $j\le k$ is strongly independent if there are no integers $z_1,\ldots,z_j$, not all zero, with $|z_i|\le\rho$ and $\sum_iz_iw_i\equiv0\pmod m$. The empty list is strongly independent, and every sublist of a strongly independent list is strongly independent.

\begin{lemma}[Few forbidden weights]\label{lem:forbidden}
Let $w_1,\ldots,w_j$ be a strongly independent list with $j<k$. Then there are at most
\[
f=2\rho^2(2\rho+1)^{k-1}
\]
residues $w\in\Z_m$ such that the list $w_1,\ldots,w_j,w$ is not strongly independent.
\end{lemma}
\begin{proof}
Suppose that $w_1,\ldots,w_j,w$ is not strongly independent, and consider a relation
\[
z\,w+\sum_{i=1}^jz_iw_i\equiv0\pmod m,\qquad |z|\le\rho,\ |z_i|\le\rho,
\]
with not all coefficients zero. If $z=0$, this is a relation among $w_1,\ldots,w_j$, which contradicts their strong independence. Hence $0<|z|\le\rho$. There are at most $2\rho(2\rho+1)^j\le2\rho(2\rho+1)^{k-1}$ choices of the coefficients $z,z_1,\ldots,z_j$ with $z\neq0$. For each choice, the congruence $zw\equiv-\sum_iz_iw_i\pmod m$ has at most $\gcd(z,m)\le|z|\le\rho$ solutions $w\in\Z_m$. Multiplying the two bounds proves the lemma.
\end{proof}

\begin{lemma}[Grouping]\label{lem:grouping}
There is an absolute constant $a'$ such that the following holds. Given $n$ items with weights at most $t$, we can partition them, in $O(n\log n+n\,2^{a'k^2\log(ks)})$ time, into strongly independent batches of $k$ items each, and a remainder whose items have at most $f+k$ distinct weights.
\end{lemma}
\begin{proof}
We sort the items by weight and keep a linked list of the nonempty weight classes. Since all weights are smaller than $m$, distinct weights are distinct residues modulo $m$. While the list contains more than $f+k$ classes, we build one batch greedily, as follows. We start with the empty list and extend it $k$ times. In the extension step with a current strongly independent list $w_1,\ldots,w_j$ for some $j<k$, we scan the classes in the order of the linked list. We skip the at most $j$ classes that already contributed an item to the batch, and for every other class with weight $w$ we test whether $w_1,\ldots,w_j,w$ is strongly independent, by checking all coefficient vectors with $z\neq0$ as in the proof of \cref{lem:forbidden}. We stop at the first class that passes the test.

By \cref{lem:forbidden}, at most $f$ weights fail the test, so the scan stops after at most $f+k+1$ classes; such a class exists, since the list has more than $f+k$ classes. Once the batch has $k$ weights, we remove one item from each of the $k$ chosen classes, and delete the classes that become empty. We repeat until at most $f+k$ classes remain.

Every batch contains $k$ items with pairwise distinct weights, and by construction its weights form a strongly independent list. Every test checks at most $2\rho(2\rho+1)^{k-1}$ coefficient vectors, each in $O(k)$ time, and every batch performs at most $k(f+k+1)$ tests. Since $\rho=2^{2k+3}k^2s$, both $(2\rho+1)^k$ and $f$ are at most $2^{a'k^2\log(ks)/3}$ for a suitable absolute constant $a'$, and so every batch takes $2^{a'k^2\log(ks)}/k$ time after enlarging $a'$. There are at most $n/k$ batches, which gives the claimed bound, together with $O(n\log n)$ for sorting.
\end{proof}

\section{Adding a Weight Class}\label{sec:classes}

In this section, we recall the concave update of Axiotis and Tzamos~\cite{axiotis2019capacitated} (\cref{fact:concave}), which we use for the items that are not placed in strongly independent batches. We include the proof for completeness.

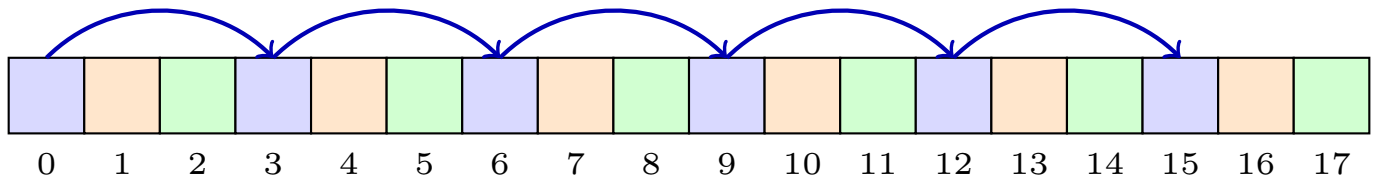
\begin{figure}[h]
\centering
\begin{tikzpicture}[font=\small,x=.5cm,y=.5cm]
\foreach \i in {0,...,17}{
  \pgfmathtruncatemacro\r{mod(\i,3)}
  \ifcase\r \def\col{blue!15}\or \def\col{orange!20}\or \def\col{green!18}\fi
  \draw[fill=\col] (\i,0) rectangle (\i+1,1);
  \node at (\i+.5,-.4) {\tiny\i};
}
\foreach \i in {0,3,...,12}{\draw[->,blue!70!black,thick] (\i+.5,1) to[bend left=45] (\i+3.5,1);}
\node[anchor=north] at (9,-.9) {$w=3$: three independent residue classes, each a concave $(\max,+)$ update};
\end{tikzpicture}
\caption{Adding a weight class of weight $w=3$. Capacities in different residue classes modulo $w$ never interact. Within one class, the update is a $(\max,+)$-convolution with the concave sequence $\sigma$, which SMAWK computes in linear time.}\label{fig:class}
\end{figure}

\begin{lemma}[\cite{axiotis2019capacitated}]\label{lem:class}
Let $A$ be a profile with nonnegative entries, and consider $b$ items of the same weight $w$ with profits $p_1\ge p_2\ge\cdots\ge p_b$. Then the profile
\[
B[c]=\max_{0\le j\le\min\{b,\lfloor c/w\rfloor\}}\big(A[c-jw]+\sigma(j)\big),\qquad\text{where }\sigma(j)=p_1+\cdots+p_j,
\]
obtained by adding the $b$ items to $A$, can be computed in $O(t+b)$ time.
\end{lemma}
\begin{proof}
Taking $j$ items of weight $w$, the most profitable choice is the $j$ items of largest profit, so $B$ is indeed the result of adding the $b$ items to $A$. We compute the prefix sums $\sigma(0),\ldots,\sigma(b)$ in $O(b)$ time.

The capacities split into the $w$ residue classes modulo $w$, and the update does not mix them (see \cref{fig:class}). Fix a residue $c_0\in\{0,\ldots,w-1\}$, and let $\alpha_l=A[c_0+lw]$ for $0\le l\le\ell$, where $\ell=\lfloor(t-c_0)/w\rfloor$. Writing $c=c_0+iw$, we need, for every $0\le i\le\ell$,
\[
\beta_i=B[c_0+iw]=\max_{\substack{0\le l\le i\\ i-l\le b}}\big(\alpha_l+\sigma(i-l)\big).
\]
The constraints $l\le i$ and $i-l\le b$ say that we take between $0$ and $b$ items. To remove them, we extend $\sigma$ to all integers and replace the constraints by penalties: we continue $\sigma$ linearly to the left with slope $\kappa$ and to the right with slope $-\kappa$, for a number $\kappa$ so large that a penalized choice is always worse than the feasible choice $l=i$ of taking no item. Let $\kappa=1+2\max_cA[c]+2\sigma(b)$, and define
\[
\hat\sigma(j)=\begin{cases}\kappa\,j&\text{if }j<0,\\ \sigma(j)&\text{if }0\le j\le b,\\ \sigma(b)-\kappa\,(j-b)&\text{if }j>b.\end{cases}
\]
The increments of $\hat\sigma$ are $\kappa$ for $j<0$, then $p_1\ge\cdots\ge p_b$, which are all smaller than $\kappa$, and then $-\kappa$. They are nonincreasing, so $\hat\sigma$ is concave. Moreover, an infeasible pair $(i,l)$ never wins: if $l>i$, then
\begin{align*}
\alpha_l+\hat\sigma(i-l)&\le\max_cA[c]-\kappa &&\text{(since $i-l\le-1$)}\\
&<0\\
&\le\alpha_i+\sigma(0) &&\text{(since $A$ is nonnegative)},
\end{align*}
and if $i-l>b$, then similarly $\alpha_l+\hat\sigma(i-l)\le\max_cA[c]+\sigma(b)-\kappa<0\le\alpha_i+\sigma(0)$. Hence $\beta_i=\max_{0\le l\le\ell}M[i,l]$ for the matrix $M[i,l]=\alpha_l+\hat\sigma(i-l)$. For all $i<\ell$ and $l<\ell$,
\begin{align*}
&\big(M[i,l]+M[i+1,l+1]\big)-\big(M[i,l+1]+M[i+1,l]\big)\\
&\qquad=2\hat\sigma(i-l)-\hat\sigma(i-l-1)-\hat\sigma(i-l+1)\\
&\qquad\ge0 &&\text{(concavity of $\hat\sigma$)},
\end{align*}
so $M$ is an \emph{inverse Monge} matrix, that is, $M[i,l]+M[i+1,l+1]\ge M[i,l+1]+M[i+1,l]$ for all $i$ and $l$, and its row maxima can be computed by the SMAWK algorithm~\cite{aggarwal1987geometric} with $O(\ell+1)$ evaluations of entries of $M$, each in constant time. Summing over all residues gives $O(t+w)=O(t)$, since $w\le t$.
\end{proof}

\section{Proof of the Main Theorem}\label{sec:main}

In this section, we prove \cref{thm:main}. Let $a$ be the constant of \cref{lem:list} and $a'$ the constant of \cref{lem:grouping}. We assume that $n$ is larger than a sufficiently large absolute constant; for smaller $n$, Bellman's algorithm runs in $O(t)=O(nt\log\log\log n/\log\log n)$ time. We choose
\[
k=\Big\lfloor\frac{\gamma\log\log n}{\log\log\log n}\Big\rfloor\qquad\text{and}\qquad s=k,
\]
where $\gamma>0$ is a sufficiently small absolute constant, chosen below. The running time we have to prove is $O(n+nt/k)$. We first verify that the parameters satisfy the conditions of \cref{lem:fastbatch,lem:grouping}.

\begin{itemize}
\item \emph{The cube is small.} Since $\log(k+1)\le\log\log\log n$ for large $n$,
\begin{align*}
\log v&=k\log(s+1)\\
&\le\frac{\gamma\log\log n}{\log\log\log n}\cdot\log\log\log n\\
&=\gamma\log\log n,
\end{align*}
so $v\le(\log n)^{\gamma}\le(\log n)^{1/4}\le\lambda^{1/4}$ for $\gamma\le1/4$. Also $k\le\lambda$, and $s=k\ge2^{a+1}$ for large $n$.
\item \emph{The grouping is cheap.} We have $k^2\log(ks)\le\gamma^2(\log\log n)^2$, so
\begin{equation}\label{eq:small}
2^{a'k^2\log(ks)}\le2^{a'\gamma^2(\log\log n)^2}\le\sqrt n\qquad\text{for large }n.
\end{equation}
In particular, the number $f+k$ of distinct weights in the remainder of \cref{lem:grouping} is at most $\sqrt n$.
\end{itemize}

We distinguish two cases, depending on how $t$ compares with $n$.

\paragraph{Case 1: $t\le n/k$.} In this case we do not need batches. We bucket the items by weight in $O(n+t)$ time. An optimal solution uses at most $\lfloor t/w\rfloor$ items of weight $w$, and if it uses $j$ items of weight $w$, we may assume that they are the $j$ most profitable ones. Hence, from every class of weight $w$ we keep only its $\lfloor t/w\rfloor$ most profitable items, which we find by linear-time selection. The number of kept items is at most
\[
\sum_{w=1}^t\Big\lfloor\frac tw\Big\rfloor\le t(1+\ln t),
\]
and sorting each class by profit takes $O(t\log^2(t+1))$ time in total. We then add the at most $t$ weight classes one after another using \cref{lem:class}, in $O(t^2+t\log t)$ time. Altogether, the running time is
\begin{align*}
O\big(n+t^2+t\log^2(t+1)\big)&=O(n+t^2)\\
&=O\Big(n+\frac{nt}{k}\Big) &&\text{(since $t\le n/k$)}.
\end{align*}

\paragraph{Case 2: $t>n/k$.} We partition the items using \cref{lem:grouping} into at most $n/k$ strongly independent batches and a remainder with at most $f+k$ distinct weights. We start with the zero profile, and we add every batch using \cref{lem:fastbatch}, after the preprocessing step of \cref{lem:fastbatch} that depends only on $k$ and $s$. We then add the remainder, class by class, using \cref{lem:class}, after sorting every class by profit. The profile at the end is the profile of all items, and its last entry is $\OPT$. The running time is summarized in the following table.

\begin{center}
\renewcommand{\arraystretch}{1.25}
\begin{tabular}{|l|l|l|}
\hline
Step & Time & Why it is $O(n+nt/k)$\TBstrut\\
\hline
Grouping (\cref{lem:grouping}) & $O(n\log n+n\sqrt n)$ & $n/k^2<t/k$, so $\sqrt n\le n/k^2<t/k$ \\
Preprocessing of $k$ and $s$ & $O(kv^2)$ & $kv^2\le k(\log n)^{1/2}\le n$ \\
Batches (\cref{lem:fastbatch}) & $\frac nk\cdot O\big(t+kv+\mathrm{poly}(k,\log t)\big)$ & $kv$ and $\mathrm{poly}(k,\log t)$ are $O(t)$ \\
Remainder (\cref{lem:class}) & $O(n\log n+\sqrt n\,t)$ & $\sqrt n\le n/k$ \\
\hline
\end{tabular}
\end{center}

Let us verify the last column. Since $t>n/k$, we have $t/k>n/k^2$, which is larger than both $\sqrt n$ and $\log n$ for large $n$; hence $n\log n$ and $n\sqrt n$ are $O(nt/k)$. In the third row, $kv\le k(\log n)^{1/4}<n/k<t$, and every fixed polynomial in $k$ and $\log t$ is $O(t)$, since $k\le\log\log n$ and $t>n/k$ are both large. In the last row, $\sqrt n\,t\le nt/k$. Hence the total running time is $O(n+nt/k)$.

\paragraph{Memory and recovering a solution.} In both cases, the algorithm keeps only the current profile, the next profile, the items, the masks of the preprocessing step, and the workspace of a single batch, which by \cref{lem:list} is $O(m+k|\mathcal{O}|+\mathrm{poly}(k,\log m))=O(t)$ words. Hence it uses $O(n+t)$ words. To report an optimal set of items, we store, for every stage and every capacity, the choice that attains the new value: the subset $\delta$ of the batch, as in \cref{rem:witness}, or the number of items taken from a weight class. There are at most $n/k+\sqrt n=O(n/k)$ stages in Case 2, and at most $t\le n/k$ stages in Case 1, so this takes $O(t\cdot n/k)$ additional words, and backtracking from capacity $t$ through the stages recovers an optimal set in time linear in the number of stages plus $n$. This completes the proof of \cref{thm:main}.\QEDA

\section{Conclusion and Open Problems}\label{sec:conclusion}

We gave the first algorithm that improves upon Bellman's dynamic program for 0-1 knapsack in general: it saves a factor of $\Theta(\log\log n/\log\log\log n)$ on every instance, for every relation between the number of items $n$ and the capacity $t$, and without any assumption on the weights or the profits. The main ingredient is a batch update: if the weights of $k$ items have no short linear relation modulo a power of two, then the capacities can be tiled by small $k$-dimensional cubes, and inside each cube a change of variables (the potential $\inner px$) makes the order of the candidate solutions independent of the capacity, so that bit-level parallelism processes the whole cube in linear time. We conclude with a few open problems.

\begin{itemize}
\item The saving of our algorithm is limited by the size of the cubes, which must fit in a machine word, and by the cost of finding strongly independent batches. Can the saving be improved to $\log^{\Omega(1)}n$ for every $n$ and $t$? For edit distance, where the entries of the table are small, Masek and Paterson~\cite{masek1980faster} save a factor of $\log n$, and a factor of $\log^2n$ on the unit-cost RAM; it would be interesting to know whether a comparable saving is possible for knapsack, where the entries are arbitrary.
\item Our batch update applies to any profile, not only to the profiles of knapsack instances. Is there a version of our technique for other dynamic programs of the form $B[c]=\max_\delta(A[c-\inner w\delta]+\inner p\delta)$, such as unbounded knapsack, bounded knapsack, or multiple-choice knapsack?
\item When $n\ge t^{1-\mu}$ for a small constant $\mu>0$, a polynomial saving follows from the reduction of Cygan et al.~\cite{cygan2019problems} to $(\max,+)$-convolution combined with the recent truly subcubic algorithms for all-pairs shortest paths~\cite{alman2026truly,saha2026simple}. Can one obtain a polynomial saving, or any saving that is polynomial in $\log n$, when $n$ is much smaller than $t$? As noted by Cygan et al., even an $O(t+n^{O(1)})$ algorithm is not ruled out by known lower bounds.
\item Our algorithm is deterministic but uses LLL reduction and fusion nodes. Is there a simpler algorithm, possibly randomized, that beats $O(nt)$ by an unbounded factor for every $n$ and $t$?
\end{itemize}

\section*{Use of AI}

We obtained the results of this paper through interactive discussions with ChatGPT and Claude. All proofs are given in full in the paper. The authors have verified all proofs and take full responsibility for the correctness of the results.

\bibliographystyle{unsrtnat}	
\bibliography{draft}
\appendix

\end{document}